\documentclass[aps,prb,twocolumn,superscriptaddress]{revtex4-2}
\usepackage{bm}                     
\usepackage{graphicx}               
\usepackage{graphics}               
\usepackage{amsmath}                
\usepackage{amsfonts}               
\usepackage{amssymb}                
\usepackage{makeidx}  
\usepackage{dsfont}
\usepackage{wasysym}                
\usepackage{bbold}                  
\usepackage[makeroom]{cancel}       
\usepackage{booktabs}               
\usepackage[utf8]{inputenc}         
\usepackage[normalem]{ulem}         
\usepackage{xcolor}                 
\usepackage{soul}                   
\usepackage{float}                  
\usepackage{physics}                
\usepackage{IEEEtrantools}          

\usepackage{mathrsfs, amssymb, bm}

\usepackage[T1]{fontenc}
\usepackage[utf8]{inputenc}

\newcommand{\be}{\begin{equation}}
\newcommand{\ee}{\end{equation}}
\newcommand{\ba}   {\begin{eqnarray}}
\newcommand{\ea}   {\end{eqnarray}}

\usepackage[unicode=true,pdfusetitle,
 bookmarks=true,bookmarksnumbered=false,bookmarksopen=false,
 breaklinks=false,pdfborder={0 0 1},backref=false,colorlinks=false]
 {hyperref}
\hypersetup{
 colorlinks,linkcolor=blue,citecolor=blue,urlcolor=blue}

\definecolor{navy}{RGB}{0,0,128}
\definecolor{royalblue}{RGB}{65,105,225}
\definecolor{darkorange}{RGB}{204,85,0} 
\definecolor{forestgreen}{RGB}{34,139,34}

\begin{document}

\preprint{APS/123-QED}
\title{From quadrupole topology to magnetic octupoles in altermagnets}



%

\author{Lucas L. Lage }
\email{lucaslagedoc@gmail.com}
\affiliation{Centro Brasileiro de Pesquisas Físicas (CBPF), Rua Dr Xavier Sigaud 150, Urca, 22290-180, Rio de Janeiro-RJ, Brazil}

\author{Ramon Cardias}
\affiliation{Centro Brasileiro de Pesquisas Físicas (CBPF), Rua Dr Xavier Sigaud 150, Urca, 22290-180, Rio de Janeiro-RJ, Brazil}

\author{Tatiana G. Rappoport}
\email{tatiana.rappoport@inl.int}
\affiliation{Centro Brasileiro de Pesquisas Físicas (CBPF), Rua Dr Xavier Sigaud 150, Urca, 22290-180, Rio de Janeiro-RJ, Brazil}
\affiliation{International Iberian Nanotechnology Laboratory (INL), Av. Mestre José Veiga, 4715-330 Braga, Portugal}

\date{\today}

\begin{abstract}

Altermagnets combine spin-split electronic bands with compensated magnetic order. Their combination with higher-order topology offers a route to spin-selective corner and hinge states without a net magnetization. Here, we construct a simple altermagnetic extension of the Benalcazar–Bernevig–Hughes quadrupole insulator to identify the ingredients controlling these states. Boundary orientation selects the edge spin polarization, while edge topology can change without closing the bulk gap. A real-space Resta calculation reveals a finite magnetic octupole, while the charge quadrupole vanishes modulo one. Stacking the layers extends the spin-selective boundary states to hinges and side surfaces. We use this description to interpret first-principles-derived results for monolayer Mn$_2$F$_2$, accounting qualitatively for the reversal of its corner-spin pattern between different energies and the complementary quadrupole moments of its spin sectors.

\end{abstract}


\maketitle

\textcolor{blue}{\textit{Introduction.---}} 
Altermagnets combine compensated magnetic order with spin-split
electronic bands, offering new possibilities for spintronics without
a net magnetization \cite{Smejkal2022,Libor2022,Tamang2025}.
In these collinear magnets, crystal symmetries relate opposite spin
sectors at different momenta, allowing spin splitting without spin-orbit coupling. This combination makes altermagnets attractive for spin-current generation and magnetic memories, enabling electrical control and readout of magnetic information
\cite{GonzalezHernandez2021,Smejkal2022Magnetoresistance}.
Experiments have progressed from observations of spin-split bands in MnTe and CrSb \cite{Krempasky2024,Reimers2024} to spin
injection and current-induced torques in magnetic heterostructures
\cite{Bose2022,Mencos2026}.
Symmetry-based tight-binding models connect magnetic order to crystal structure and show how crystal symmetry constrains the momentum dependence and nodes of the spin splitting \cite{Roig2024,Huo2026,Li2025,Leeb2026,Misawa2026}.

Crystal symmetries also play a central role in higher-order topological insulators (HOTIs)
\cite{BenalcazarScience2017,BenalcazarPRB2017,Schindler2018}.
Second-order phases host corner states with gapped edges in two dimensions and hinge modes with gapped surfaces in three dimensions. Reflection and rotation symmetries can protect this
higher-order topology and constrain the associated boundary
charges and modes. The Benalcazar--Bernevig--Hughes (BBH) quadrupole insulator relates a quantized bulk electric quadrupole moment to polarized
edges and fractional corner charges
\cite{BenalcazarScience2017,BenalcazarPRB2017}.
Its simple lattice construction makes the roles of hopping
geometry and protecting symmetries explicit. Experimental
realizations of higher-order topology span microwave resonators
and electrical circuits \cite{Peterson2018,SerraGarcia2019},
mechanical and acoustic systems
\cite{SerraGarcia2018,Xue2019,Ni2019}, and optical platforms,
including silicon photonics and laser-written waveguide arrays
\cite{Mittal2019,ElHassan2019}.
In electronic materials, spectroscopic and transport evidence has been reported in bismuth,
Bi$_4$Br$_4$, and multilayer WTe$_2$
\cite{Schindler2018Bismuth,Noguchi2021,Choi2020}.

Combining altermagnetism with higher-order topology offers a route
to spin-selective corner and hinge states without a net
magnetization. In topological-insulator--altermagnet
heterostructures, magnetic coupling can gap the helical edges
with orientation-dependent masses, producing corner states
whose positions can be controlled by the N{\'e}el vector
\cite{Li2024}. Higher-order topology can also emerge when compensation between layers preserves bulk spin degeneracy \cite{Liu2026}.
Other routes exploit coupled Chern-insulator layers
\cite{Kehan2025}, while first-principles studies have identified
higher-order topology and spin-dependent boundary states in
intrinsic compensated magnetic compounds
\cite{Gong2024,Yang2025,He2025,Ning2026}.
These studies reveal distinct roles for magnetic order, crystal symmetry, and interlayer coupling. Starting from a quadrupole insulator offers a complementary approach: its established topology lets us identify how altermagnetic order modifies the boundary
states and how their spin polarization is reflected in
electric and magnetic multipoles.

In this Letter, we use a real-space generalized Resta
formulation \cite{Kang2019,Wheeler2019,Resta1998} to connect magnetic octupoles with
higher-order boundary states in altermagnets. A simple
extension of the BBH quadrupole insulator separates the roles
of spin-dependent hopping and staggered exchange. At $m=0$,
the hopping anisotropy produces altermagnetism while retaining
protected corner states in each conserved spin sector, whose
charge quadrupoles sum to an integer. Staggered exchange
breaks the BBH protecting symmetries and produces complementary
corner-spin patterns at different energies. The real-space
calculation characterizes the occupied state as a whole,
revealing a finite, nonquantized magnetic octupole that
survives in the thermodynamic limit, while the charge
quadrupole remains zero modulo one. Applying the same
formulation to first-principles-derived monolayer Mn$_2$F$_2$
provides a quantitative connection to the model, alongside
the reversal of its corner-spin pattern between different
energies. Stacking extends the boundary spin patterns to
hinges and side surfaces.

\begin{figure}[h]
    \centering
    \includegraphics[width=\linewidth]{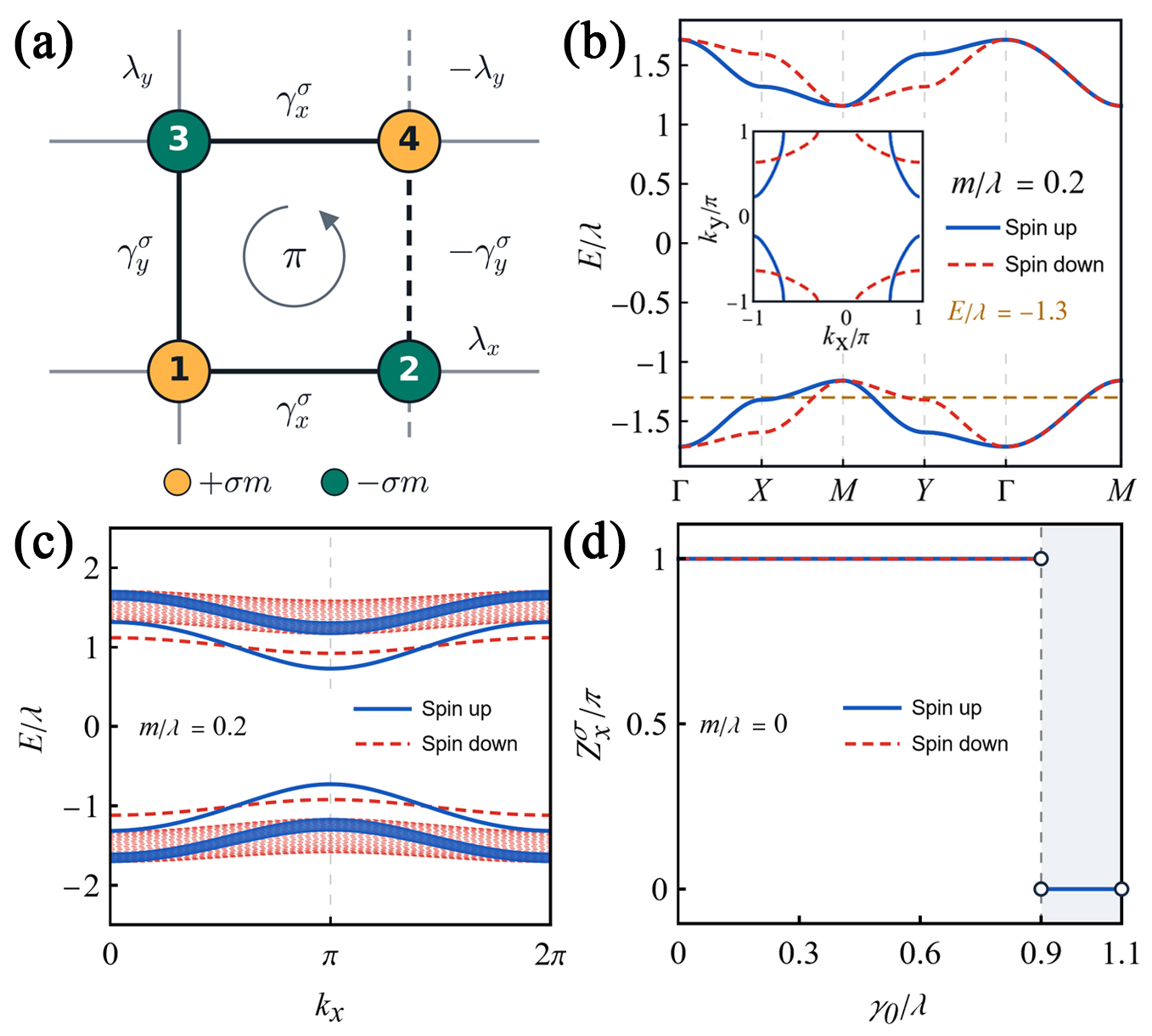 }
   \caption{Altermagnetic BBH model with $d_{x^2-y^2}$ spin splitting.(a) Four-orbital unit cell with spin-dependent intracell hoppings, negative bonds (dashed), and staggered exchange $\pm\sigma m$. (b) Bulk bands and constant-energy contours at $E/\lambda=-1.3$ (inset). (c) Ribbon spectrum with periodic $x$ and open $y$. (d) Zak phase in the chiral limit ($m=0$). Blue solid and red dashed lines denote spin up and down, respectively. We set $\delta\gamma=0.1\lambda$ and $\gamma_0=0.2\lambda$, $m=0.2\lambda$ in (b) and (c).}
   \label{fig1}
\end{figure}

\textcolor{blue}{\textit{Model.---}} 
To identify the microscopic ingredients governing spin-selective
boundary states in higher-order topological altermagnets,
we introduce a spinful extension of the BBH quadrupole
insulator \cite{BenalcazarScience2017,BenalcazarPRB2017}.
We consider a square lattice with four orbitals per unit cell,
as illustrated in Fig.~\ref{fig1}(a).

The effective Hamiltonian conserves the spin projection
along $z$ and therefore decomposes into independent spin
sectors,
$H(\bm{k})=H^\uparrow(\bm{k})\oplus H^\downarrow(\bm{k})$.
We introduce a spin-dependent intracell hopping anisotropy
whose principal axes are interchanged between opposite spins,
\begin{equation}
\gamma_x^\sigma=\gamma_0+\sigma\delta\gamma,
\qquad
\gamma_y^\sigma=\gamma_0-\sigma\delta\gamma,
\label{eq_anisotropy}
\end{equation}
where $\sigma=\pm1$ denotes spin up and down, respectively.
The parameters $\gamma_0$ and $\delta\gamma$ determine the
average intracell hopping and its anisotropy.
The intercell hoppings are spin independent,
$\lambda_x=\lambda_y=\lambda$.
We use $\lambda$ as the energy unit and set the lattice
constant to unity.

In the orbital basis $(\phi_1,\phi_2,\phi_3,\phi_4)^T$, the hopping Hamiltonian reads
\begin{equation}
H_{\mathrm{BBH}}^\sigma(\bm{k})=\begin{pmatrix}
0&q_x^\sigma&q_y^\sigma&0\\
(q_x^\sigma)^*&0&0&-q_y^\sigma\\
(q_y^\sigma)^*&0&0&q_x^\sigma\\
0&-(q_y^\sigma)^*&(q_x^\sigma)^*&0
\end{pmatrix},
\label{eq_HBBH}
\end{equation}
with $q_\alpha^\sigma(\bm{k})=\gamma_\alpha^\sigma+\lambda e^{-ik_\alpha}$
and $\alpha=x,y$. The negative vertical bonds in Fig.~\ref{fig1}(a)
implement the BBH $\pi$ flux. Equivalently,
$H_{\mathrm{BBH}}^\sigma=\sum_{\mu=1}^{4}d_\mu^\sigma\Gamma_\mu$,
where $q_x^\sigma=d_4^\sigma-id_3^\sigma$,
$q_y^\sigma=d_2^\sigma-id_1^\sigma$,
$\Gamma_{1,2}=\tau_{y,x}\otimes\tau_z$, and
$\Gamma_{3,4}=\tau_0\otimes\tau_{y,x}$.
Here $\tau_i$ are orbital Pauli matrices, $\tau_0$ is the
two-dimensional identity, and $s_i$ denotes physical-spin
Pauli matrices.

For $\delta\gamma=0$, the model reduces to two identical BBH
copies, each quadrupolar for $|\gamma_0|<\lambda$.
Finite $\delta\gamma$ breaks fourfold rotation within each spin
sector but preserves a fourfold spatial rotation combined with
a $\pi$ spin rotation exchanging the sectors,
$[C_{2x}\Vert C_{4z}]$. This generates altermagnetic spin
splitting with global spin compensation. The hopping anisotropy
preserves chiral symmetry and the BBH reflections in each
sector. Thus, for $|\gamma_x^\sigma|,|\gamma_y^\sigma|<\lambda$,
each conserved spin sector retains protected corner modes,
pinned to zero energy in the thermodynamic limit.
Altermagnetism and spin-sector higher-order topology already
coexist without staggered exchange.

To separate the corner levels in energy, we add staggered
on-site exchange while preserving the combined rotation,

\begin{equation}
H^\sigma(\bm{k})=H_{\mathrm{BBH}}^\sigma(\bm{k})+\sigma mM,
\label{eq_hfull}
\end{equation}
where $M=\mathrm{diag}(1,-1,-1,1)$ distinguishes the two sublattices. The staggered exchange term couples the spin polarization to the sublattice character of the corner modes, shifting their energies to $E\simeq\pm m$ and producing complementary spin textures at opposite energies. As indicated by the orange and green sites in Fig.~\ref{fig1}(a), the exchange term acts with opposite signs on orbitals $(1,4)$ and $(2,3)$ and reverses between spin sectors. Since $M$ is also the chiral operator of the unperturbed BBH Hamiltonian, $\{H_{\mathrm{BBH}}^\sigma,M\}=0$, a finite $m$ breaks chiral symmetry, $\{H^\sigma,M\}=2\sigma m I_{4}$, and the BBH reflections within each spin sector, while preserving the combined spin and spatial rotation symmetry. The resulting bulk spectrum is given by $E_\pm^\sigma(\bm{k})=\pm\sqrt{|q_x^\sigma|^2+|q_y^\sigma|^2+m^2}$. The distinct roles of the hopping anisotropy and the staggered exchange term become apparent from the difference between the squared band energies,
\begin{equation}
(E_+^\uparrow)^2-(E_+^\downarrow)^2=4\lambda\delta\gamma(\cos k_x-\cos k_y).
\label{eq_spin_splitting}
\end{equation}
The exchange cancels from Eq.~\eqref{eq_spin_splitting}, leaving
the $d_{x^2-y^2}$ spin splitting controlled by $\delta\gamma$
[Fig.~\ref{fig1}(b)]. Its sign reverses between $X=(\pi,0)$
and $Y=(0,\pi)$, with degeneracy along the Brillouin-zone
diagonals, including $\Gamma$--$M$. The constant-energy contours
at $E/\lambda=-1.3$ are related by a $90^\circ$ rotation (inset),
underlying the orientation dependence of the boundary spin
polarization.

Both parameters contribute to the bulk gap. For
$\gamma_0\geq|\delta\gamma|$, the gap at $M$ is
$\Delta_{\mathrm{bulk}}=2\sqrt{2(\lambda-\gamma_0)^2+2\delta\gamma^2+m^2}$.
At the boundary transition $\gamma_0=\lambda-\delta\gamma$,
$\Delta_{\mathrm{bulk}}=2\sqrt{4\delta\gamma^2+m^2}$;
even at $m=0$, the bulk gap remains $4\delta\gamma$ while
the edge gap closes.

\textcolor{blue}{\textit{Spin-selective edge states and boundary topology.---}}
For a ribbon periodic along $x$ and open along $y$,
Fig.~\ref{fig1}(c) shows two pairs of spin-split edge bands
inside the projected bulk gap. Their energy separation allows
the boundary spin character to be selected through the chemical
potential. Similar dispersions have been predicted in
Cr$_2$Se$_2$O nanoribbons \cite{Fang2026}. Interchanging the
open and periodic directions exchanges the spin sectors,
linking boundary orientation to spin selectivity.

At $m=0$, a localized, gapped edge is characterized by the
Zak phase \cite{Zak1989,Yang2023Wannier},
$Z_x^\sigma=-\mathrm{Im}\ln\prod_{j=1}^{N_k}\langle u_j^\sigma|u_{j+1}^\sigma\rangle\pmod{2\pi},
\label{eq_zak}$
with $|u_{N_k+1}^\sigma\rangle=|u_1^\sigma\rangle$.
It equals $\pi$ for $|\gamma_x^\sigma|<\lambda$ and zero
for $|\gamma_x^\sigma|>\lambda$.
For $\delta\gamma=0.1\lambda$, both sectors have Zak phase
$\pi$ below $\gamma_0=0.9\lambda$ [Fig.~\ref{fig1}(d)].
At this value, the spin-up edge gap closes at $k_x=\pi$
in the wide-ribbon limit, changing its Zak phase to zero.
Simultaneously, the spin-down edge loses transverse localization
and merges into the bulk continuum at finite energy, making its single-edge
Zak phase undefined. The bulk stays gapped, leaving an
intermediate regime with only spin-up localized states on
horizontal edges and the opposite spin on vertical edges
(Supplementary Material, Sec.~I \cite{sup}).

Finite $m$ introduces an edge mass, avoiding the gap closing
and generally removing the single-edge Zak-phase quantization.
Directional spin selectivity persists [Fig.~\ref{fig1}(c)].

\begin{figure}[h]
    \centering
    \includegraphics[width=1.0\linewidth]{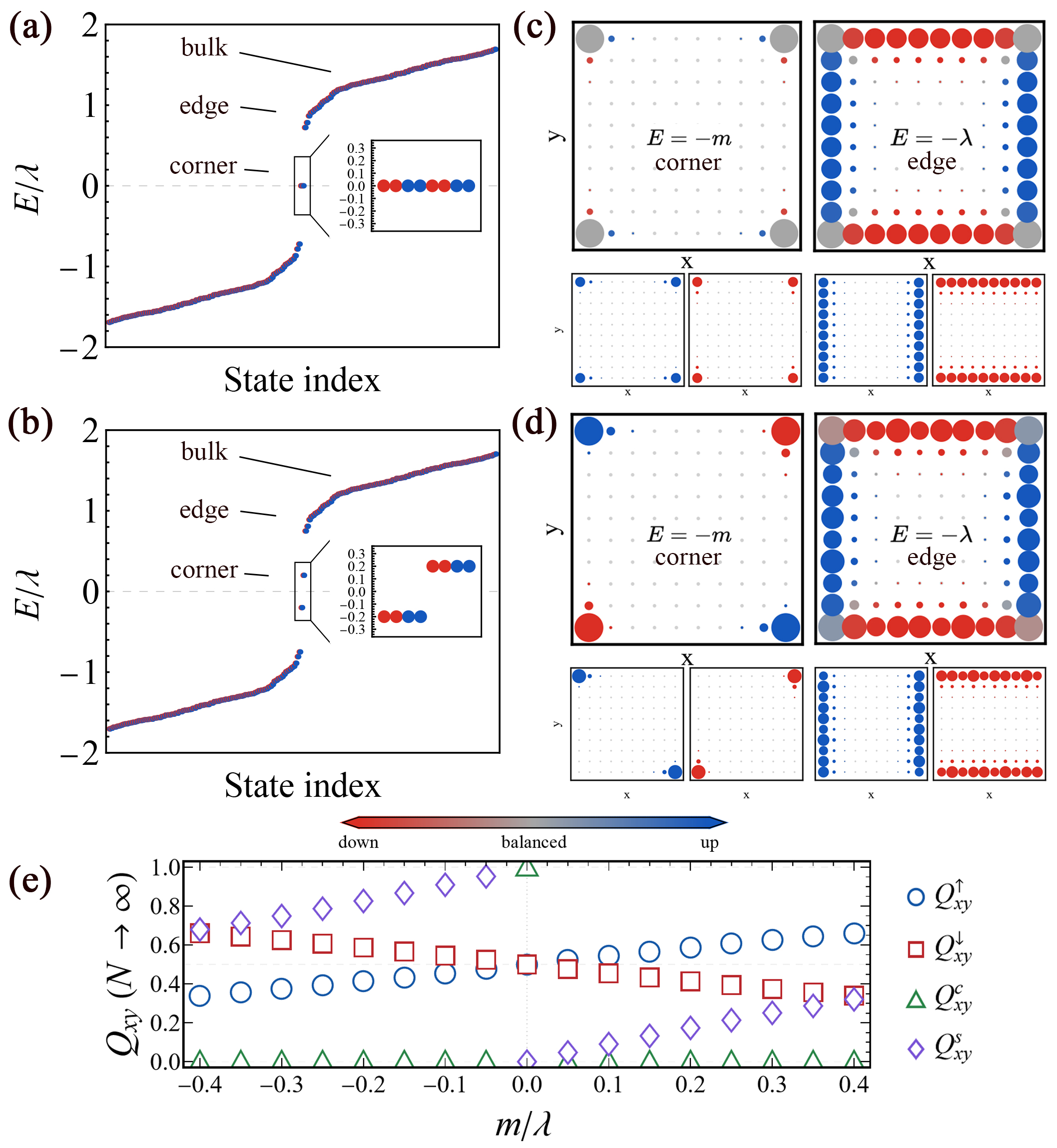 }
   \caption{Corner states and magnetic octupole in the altermagnetic BBH model.
(a),(b) Finite-flake spectra for $m=0$ and $m=0.2\lambda$.
Insets resolve the eight near-zero-energy corner modes and their splitting to $E\simeq\pm m$.
(c),(d) Corresponding spin-resolved LDOS of corner (left) and edge (right) states.
Upper maps show the combined LDOS; lower maps separate the spin contributions.
Disk sizes encode local spectral weight and colors indicate spin polarization.
(e) Thermodynamic-limit spin-sector quadrupoles $Q_{xy}^{\uparrow,\downarrow}$,
charge quadrupole $Q_{xy}^{c}$, and magnetic octupole characterized by $Q_{xy}^{s}$
versus $m/\lambda$. Moments are shown modulo one.
Parameters are $\gamma_0=0.2\lambda$ and $\delta\gamma=0.1\lambda$.}

\label{fig2}
\end{figure}

\textcolor{blue}{\textit{Spin-polarized corner states and magnetic octupolar order.---}}
Opening both directions reveals four BBH-protected corner
modes in each spin sector at $m=0$, giving eight near-zero-energy
states in total [Fig.~\ref{fig2}(a)]. Despite the hopping
anisotropy, both spins contribute equally at each corner
[Fig.~\ref{fig2}(c)]. Spin-polarized edges therefore coexist
with spin-balanced corners in the same altermagnet.

Introducing the staggered exchange term $\sigma mM$ breaks
chiral symmetry within each spin sector and splits the eight
corner modes into two groups of four states near
$E\simeq\pm m$, separated by
$\Delta_{\mathrm{corner}}\simeq2|m|$
[Fig.~\ref{fig2}(b)].
Spin-corner coupling has previously been reported in
altermagnetic HOTIs \cite{Gong2024,Yang2025}, and uniaxial
strain can lift the degeneracy between opposite-spin corner
states by breaking the crystalline symmetry relating them
\cite{Yang2025}.
In our model, the combined fourfold spatial rotation and spin
reversal relates neighboring corners with opposite spin polarizations
within each quartet.
At $E\simeq-m$, diagonally opposite corners carry the same
spin polarization, whereas adjacent corners carry opposite
polarizations [Fig.~\ref{fig2}(d)].
The complementary spin pattern occurs at $E\simeq+m$. The alternating corner-spin pattern forms a compensated
magnetic texture whose net magnetization and first spatial
moments vanish, while allowing a finite second spatial moment
$\mathcal{M}_{zxy}\propto\langle xyS_z\rangle$
\cite{Urru2022,Bhowal2024}.
This component is invariant under the combined fourfold
spatial rotation and spin reversal: both $xy$ and $S_z$
change sign, leaving their product unchanged.
The magnetic octupole therefore characterizes the spatial
arrangement of opposite spin polarizations that survives
magnetic compensation.

Magnetic octupoles have recently been formulated as
gauge-invariant bulk quantities within a quantum
thermodynamic approach \cite{SatoHayami2026}.
Here, we characterize the occupied state of finite flakes
using the real-space many-body multipole formulation
\cite{Kang2019,Wheeler2019}, which extends Resta's
formulation of electric polarization \cite{Resta1998}.
This complements the LDOS maps, which describe selected
in-gap eigenstates.

The corresponding real-space moments are defined modulo unity as

\begin{equation}
Q_{xy}^{\alpha}
=\frac{1}{2\pi}\operatorname{Im}\ln
\langle\Psi_0|\hat{U}_{xy}^{\alpha}|\Psi_0\rangle
\pmod{1},
\label{eq:Qxy_def}
\end{equation}

where $|\Psi_0\rangle$ denotes the many-body ground state and $\alpha=c,s$ labels the charge and spin contributions, respectively. The corresponding single-particle operators are defined as $
U_{xy}^{c}=\exp\left(i\frac{2\pi}{L_xL_y}s_0\otimes\hat{x}\hat{y}\right),
U_{xy}^{s}=\exp\left(i\frac{2\pi}{L_xL_y}s_z\otimes\hat{x}\hat{y}\right)$, where $s_0$ and $s_z$ act on the physical spin degree of freedom, while $\hat{x}$ and $\hat{y}$ are the position operators within each spin sector, incorporating both the unit-cell coordinates and the intracell orbital positions. Since $[H,S_z]=0$, the many-body expectation value factorizes into independent spin contributions, giving $Q_{xy}^{c}=Q_{xy}^{\uparrow}+Q_{xy}^{\downarrow} \pmod{1}, Q_{xy}^{s}=Q_{xy}^{\uparrow}-Q_{xy}^{\downarrow} \pmod{1}$. The quantity $Q^{s}_{xy}$ provides a real-space characterization of the magnetic octupolar texture through the quadrupolar distribution of the spin polarization.

At $m=0$, both sectors have
$Q_{xy}^{\uparrow}=Q_{xy}^{\downarrow}=1/2$, so
$Q_{xy}^{c}=1\equiv0\pmod{1}$ and $Q_{xy}^{s}=0$.
The integer sum does not remove the quadrupole topology of
the two conserved spin sectors. Finite staggered exchange
shifts their moments oppositely while maintaining
$Q_{xy}^{\uparrow}+Q_{xy}^{\downarrow}=1$. The charge quadrupole
remains zero modulo one, whereas
$Q_{xy}^{s}=2Q_{xy}^{\uparrow}\pmod{1}$ becomes finite and
nonquantized [Fig.~\ref{fig2}(e)].
For $m=0.2\lambda$, finite-size scaling gives
$Q_{xy}^{\uparrow}\simeq0.59$, $Q_{xy}^{\downarrow}\simeq0.41$,
and $Q_{xy}^{s}\simeq0.18$ as the system size tends to infinity
(End Matter). The calculation thus establishes a finite
magnetic-octupole signature of the occupied state that survives
the thermodynamic limit, beyond the spatial pattern of selected
corner states. At finite $m$, this nonquantized quantity
characterizes the magnetic organization of the boundary
structure inherited from the BBH quadrupole phase.

\begin{figure}[h]
    \centering
    \includegraphics[width=\linewidth]{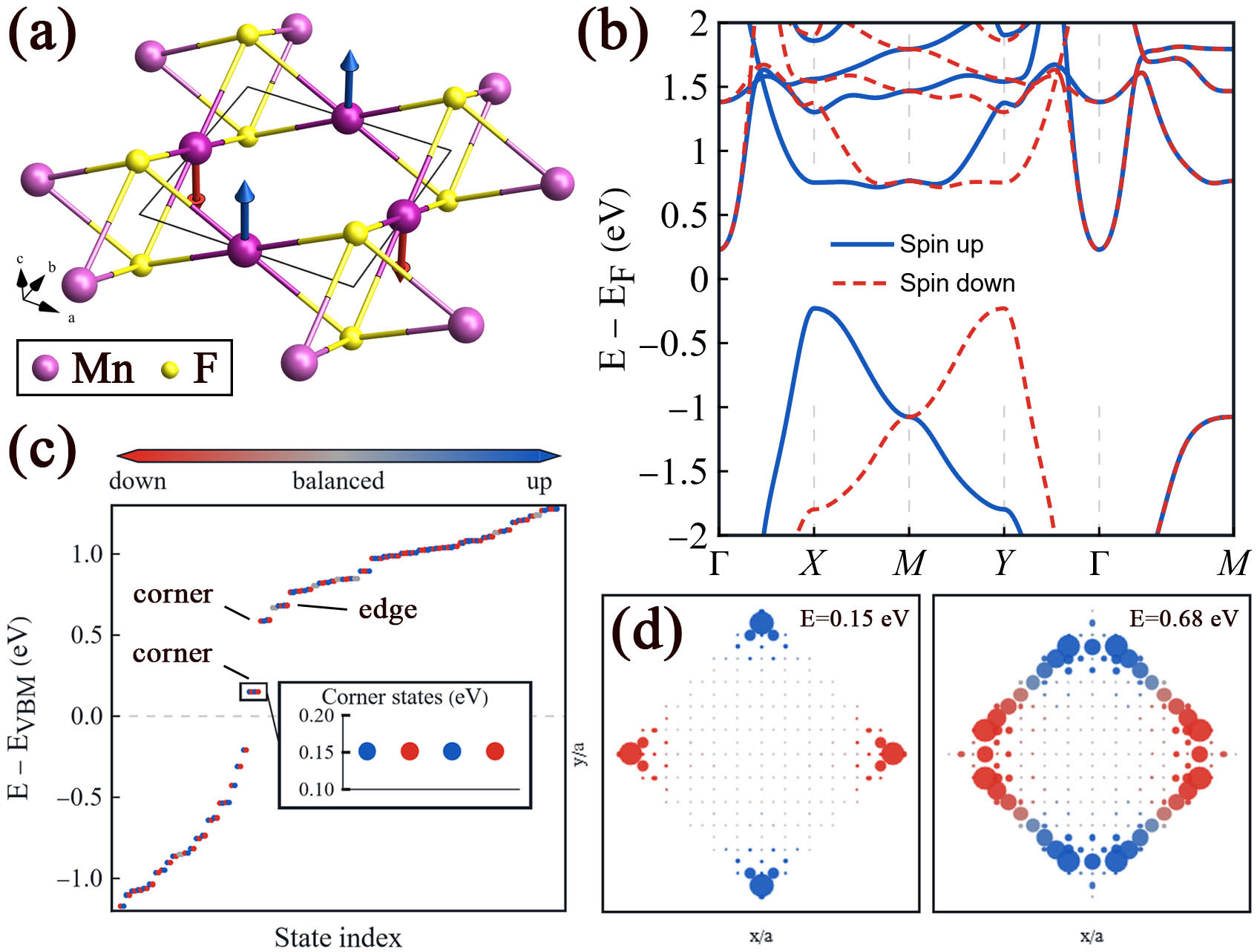}
    \caption{First-principles-derived electronic structure and boundary states of Mn$_2$F$_2$. (a) Perspective of the monolayer with spin projection within the unit cell. (b) Bulk bands referenced to $E_{\mathrm{F}}$, with blue solid and red dashed curves indicating predominantly spin-up and spin-down character. (c) Finite-flake spectrum referenced to the bulk valence-band maximum $E_{\mathrm{VBM}}$. Marker colors encode the global spin projection $\langle\sigma_z\rangle$, with gray indicating balanced spin weights. (d) LDOS of corner- and edge-localized states near $E-E_{\mathrm{VBM}}\approx0.15$ and $0.68$ eV, respectively.}
    \label{fig_ramon}
\end{figure}

\textcolor{blue}{\textit{Realization in Mn$_2$F$_2$.}}To explore whether spin-polarized in-gap corner states
and magnetic octupolar order can be realized in an
altermagnetic material, we study monolayer Mn$_2$F$_2$
using a real-space Hamiltonian derived from first-principles
calculations. Its structure, shown in Fig.~\ref{fig_ramon}(a), consists of a Mn plane sandwiched between two symmetry-related F layers. The local spin polarization is obtained by projecting all occupied Bloch states onto the atomic orbitals and integrating over the BZ. The two Mn sublattices exhibit equal and opposite out-of-plane spin polarizations, while the F atoms remain essentially unpolarized, resulting in a compensated magnetic configuration. The opposite-spin Mn sublattices are related by a fourfold spatial rotation combined with time reversal, $C_{4z}\mathcal{T}$, consistent with the alternating spin polarization captured by our spinful BBH model. The unit cell tetragonal structure belongs to the crystallographic space group $P4/mmm$ (No.123) and is related to the square-lattice monolayers Cr$_2$Br$_2$, Mn$_2$Br$_2$, V$_2$Br$_2$, and Cr$_2$Cl$_2$ ~\cite{Gong2024}. The electronic bands exhibit the characteristic momentum-dependent spin splitting of a $d$-wave altermagnet, with the predominant spin character flipped between the symmetry-related $X$ and $Y$ points, as shown in Fig.~\ref{fig_ramon}(b). We next compare its corner-spin patterns and occupied-state multipoles with those of the BBH model.

We impose open boundary conditions in both in-plane
directions and consider a diamond-shaped flake preserving
the fourfold geometry \cite{Gong2024}.
The finite-flake spectrum contains distinct groups of
corner- and edge-localized states [Fig.~\ref{fig_ramon}(c)].
For the corner states near
$E-E_{\mathrm{VBM}}\approx0.15$~eV,
the LDOS shows predominantly spin-up weight at the upper
and lower corners and spin-down weight at the left and
right corners, concentrated mainly on Mn sites
[Fig.~\ref{fig_ramon}(d)].
A second corner-state group near
$E-E_{\mathrm{VBM}}\approx0.59$~eV exhibits the reversed
spin pattern.
This energy-dependent reversal qualitatively reproduces
the complementary corner-spin configurations of the BBH
model at $E\simeq\pm m$ [Eq.~\eqref{eq_hfull}],
with opposite corners carrying the same spin polarization
and adjacent corners carrying opposite polarizations.

We apply the same real-space multipole formulation to
Mn$_2$F$_2$. With spin-orbit coupling included, the spin
sectors are identified through the positive and negative
spectral subspaces of $Ps_zP$, where $P$ projects onto
the occupied states. Within the occupied subspace of the 314-atom flake, the
projected spin spectrum is gapped around zero, allowing the
two sectors to be separated. For the diamond-shaped termination, we
evaluate the multipoles in rotated coordinates satisfying
$\hat{x}'\hat{y}'=(\hat{y}^2-\hat{x}^2)/2$.
We obtain $Q_{x'y'}^{\uparrow}\approx0.653$ and
$Q_{x'y'}^{\downarrow}\approx0.347$, yielding a vanishing
charge quadrupole modulo one and a finite magnetic octupole
characterized by $Q_{x'y'}^{s}\approx0.306$.
These complementary spin-sector moments provide the same
occupied-state characterization as in the BBH model, extending
the comparison beyond the spatial resemblance of selected
corner states.

The states near $E-E_{\mathrm{VBM}}\approx0.68$~eV
are localized along the edges, with opposite spin
polarizations on adjacent boundary segments
[Fig.~\ref{fig_ramon}(d)].
Their spatial spin-polarization pattern is rotated by
approximately $45^\circ$ relative to the BBH flake
[Fig.~\ref{fig2}(d)].
We describe this rotation phenomenologically through an
angle-dependent modulation of the intracell hopping
anisotropy, which redistributes the spin-polarized edge
weight while keeping the spin quantization axis fixed.
This construction is detailed in the End Matter.

\begin{figure}[h]
\centering
\includegraphics[width=\linewidth]{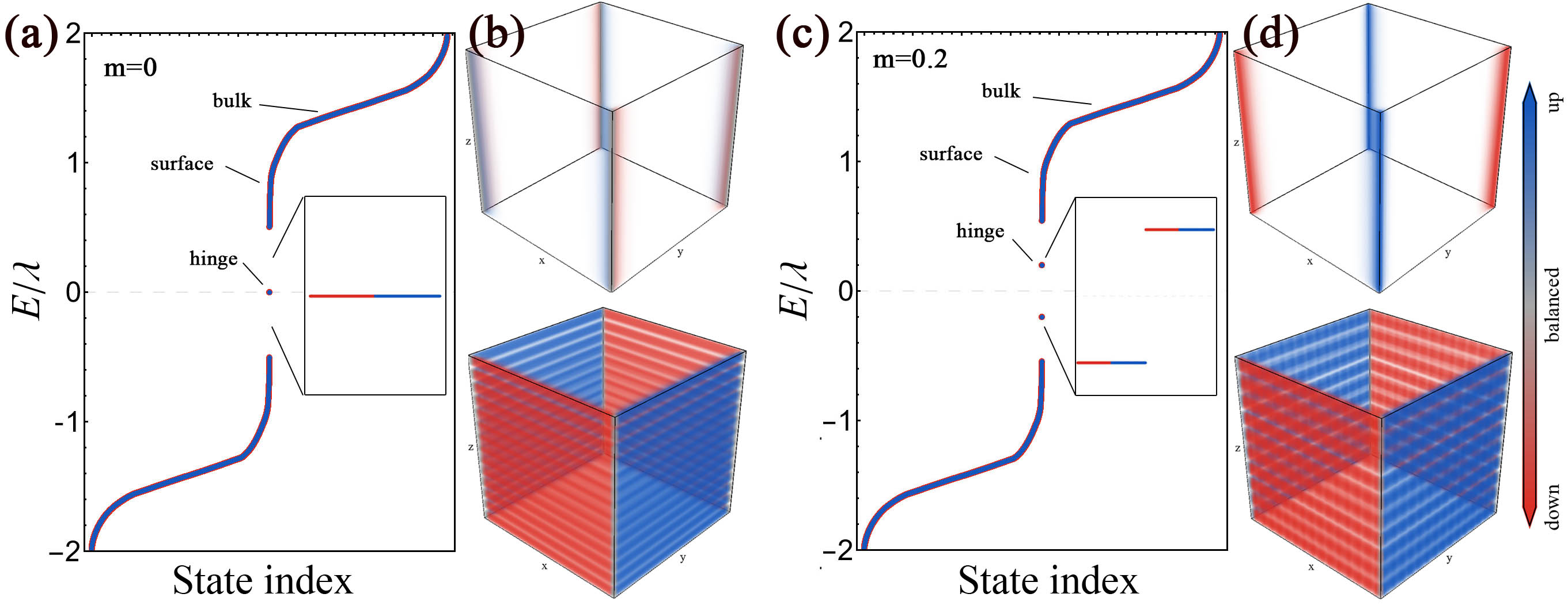}
\caption{Spin-resolved hinge and surface states in a finite altermagnetic BBH stack. (a),(c) Energy spectra for $m=0$ and $m=0.2\lambda$, respectively. Insets show the hinge states near $E=0$ and $E=\pm m$. (b),(d) Corresponding LDOS maps for hinge states near $E=-m$ (upper panels) and surface states near $E=-\lambda$ (lower panels). Opacity increases with the local spectral weight. Blue and red indicate predominantly spin-up and spin-down contributions, respectively, while gray denotes balanced spin weights. Parameters are $N_x=N_y=L_z=42$, $\gamma_0=0.2\lambda$, $\delta\gamma=0.1\lambda$, and $t_z=0.1\lambda$.}
\label{fig_3dfinite}
\end{figure}

Finally, we extend the model to three dimensions by stacking
BBH layers coupled through spin-independent interlayer hopping.
The spin-polarized corner and edge states evolve into states
localized along the vertical hinges and side surfaces,
respectively, with opposite spin polarizations on neighboring
hinges and adjacent faces [Fig.~\ref{fig_3dfinite}].
This extension, detailed in the End Matter, shows how the
spatial spin patterns of the two-dimensional model persist
in a three-dimensional geometry.
    
\textcolor{blue}{\textit{Conclusion.}} We have shown how a spinful extension of the BBH quadrupole
insulator connects altermagnetic spin splitting to spin-selective
boundary states. At $m=0$, the altermagnet retains protected corner states
in each conserved spin sector, although their charge quadrupoles
sum to an integer. Hopping anisotropy also ties edge spin
polarization to boundary orientation and permits edge transitions
without closing the bulk gap.
Staggered exchange produces complementary corner-spin patterns
at different energies. These locally uncompensated spin
polarizations form a magnetic-octupole texture while preserving
global magnetic compensation.
Using a spin-resolved generalized Resta formulation, we identify
a finite, nonquantized magnetic octupole of the occupied
state that survives in the thermodynamic limit, while the charge quadrupole vanishes
modulo one. This calculation reveals a magnetic manifestation
of the boundary structure inherited from the quadrupolar phase.
Stacking the layers extends the spin-polarized boundary states
to hinges and side surfaces.
Applying the same real-space multipole formulation to
first-principles-derived Mn$_2$F$_2$ reveals an analogous
magnetic-octupole signature, accompanied by an energy-dependent
reversal of the corner-spin pattern.
The model thus provides a simple description of how spatially
separated spin-polarized states and magnetic octupolar order
can coexist in a globally compensated altermagnet.

\begin{acknowledgments}
The authors acknowledge Kyung-Jin Lee for useful discussions. LLL and TGR thank the INCT de Nanomateriais de Carbono and CNPq for the financial support. TGR acknowledges CNPq (Grant No 305013/2024-6) FAPERJ (Grant No E-26/200.511/2026) and EIC Pathfinder OPEN grant 101129641 “OBELIX”. R. C. acknowledges CNPq through a Research Productivity Fellowship (grant No. 302974/2026-1), the National Institute of Science and Technology for Materials Informatics (INCT-MI; CNPq grant No. 406447/2022-5), and the Programa de Capacitação Institucional (PCI), funded by CNPq/MCTI/FNDCT (grant No. 402347/2026-9).

\end{acknowledgments}
\bibliography{refs}

@article{GonzalezHernandez2021,
  author = {Gonz{\'a}lez-Hern{\'a}ndez, Rafael
    and {\v{S}}mejkal, Libor
    and V{\'y}born{\'y}, Karel
    and Yahagi, Yuta
    and Sinova, Jairo
    and Jungwirth, Tom{\'a}{\v{s}}
    and {\v{Z}}elezn{\'y}, Jakub},
  title = {Efficient Electrical Spin Splitter Based on
    Nonrelativistic Collinear Antiferromagnetism},
  journal = {Phys. Rev. Lett.},
  volume = {126},
  pages = {127701},
  year = {2021},
  doi = {10.1103/PhysRevLett.126.127701}
}

@article{Smejkal2022Magnetoresistance,
  author = {{\v{S}}mejkal, Libor
    and Hellenes, Anna Birk
    and Gonz{\'a}lez-Hern{\'a}ndez, Rafael
    and Sinova, Jairo
    and Jungwirth, Tom{\'a}{\v{s}}},
  title = {Giant and Tunneling Magnetoresistance in Unconventional
    Collinear Antiferromagnets with Nonrelativistic
    Spin-Momentum Coupling},
  journal = {Phys. Rev. X},
  volume = {12},
  pages = {011028},
  year = {2022},
  doi = {10.1103/PhysRevX.12.011028}
}

@article{Bose2022,
  author = {Bose, Arnab
    and Schreiber, Nathaniel J.
    and Jain, Rakshit
    and Shao, Ding-Fu
    and Nair, Hari P.
    and Sun, Jiaxin
    and Zhang, Xiyue S.
    and Muller, David A.
    and Tsymbal, Evgeny Y.
    and Schlom, Darrell G.
    and Ralph, Daniel C.},
  title = {Tilted spin current generated by the collinear
    antiferromagnet ruthenium dioxide},
  journal = {Nature Electronics},
  volume = {5},
  pages = {267--274},
  year = {2022},
  doi = {10.1038/s41928-022-00744-8}
}

@article{Mencos2026,
  author = {Mencos, Jone
    and Badura, Antonin
    and Dolan, Eoin
    and Beckert, Sebastian
    and Gonz{\'a}lez-Hern{\'a}ndez, Rafael
    and Sigales, Nicol{\'a}s
    and Kokkeler, Tim
    and Kounta, Isma{\"i}la
    and Petit, Matthieu
    and Guillemard, Charles
    and Hellenes, Anna Birk
    and Campos, Warlley
    and Rial, Javier
    and Kriegner, Dominik
    and Baltz, Vincent
    and Hueso, Luis E.
    and Sinova, Jairo
    and Bergeret, F. Sebastian
    and Gomonay, Olena
    and Jungwirth, Tom{\'a}{\v{s}}
    and {\v{S}}mejkal, Libor
    and Michez, Lisa
    and Reichlova, Helena
    and Casanova, F{\`e}lix},
  title = {Time-reversal-symmetry-breaking spin injection
    from a compensated magnet},
  journal = {Nature},
  volume = {659},
  pages = {69--75},
  year = {2026},
  doi = {10.1038/s41586-026-11227-7}
}

@article{SerraGarcia2018,
  author = {Serra-Garcia, Marc and Peri, Valerio
    and S{\"u}sstrunk, Roman and Bilal, Osama R.
    and Larsen, Tom and Villanueva, Luis Guillermo
    and Huber, Sebastian D.},
  title = {Observation of a phononic quadrupole topological insulator},
  journal = {Nature},
  volume = {555},
  pages = {342--345},
  year = {2018},
  doi = {10.1038/nature25156}
}

@article{Xue2019,
  author = {Xue, Haoran and Yang, Yahui and Gao, Fei
    and Chong, Yidong and Zhang, Baile},
  title = {Acoustic higher-order topological insulator
    on a kagome lattice},
  journal = {Nature Materials},
  volume = {18},
  pages = {108--112},
  year = {2019},
  doi = {10.1038/s41563-018-0251-x}
}

@article{Ni2019,
  author = {Ni, Xiang and Weiner, Matthew and Al{\`u}, Andrea
    and Khanikaev, Alexander B.},
  title = {Observation of higher-order topological acoustic
    states protected by generalized chiral symmetry},
  journal = {Nature Materials},
  volume = {18},
  pages = {113--120},
  year = {2019},
  doi = {10.1038/s41563-018-0252-9}
}

@article{Mittal2019,
  author = {Mittal, Sunil and Orre, Venkata Vikram
    and Zhu, Guanyu and Gorlach, Maxim A.
    and Poddubny, Alexander and Hafezi, Mohammad},
  title = {Photonic quadrupole topological phases},
  journal = {Nature Photonics},
  volume = {13},
  pages = {692--696},
  year = {2019},
  doi = {10.1038/s41566-019-0452-0}
}

@article{ElHassan2019,
  author = {El Hassan, Ashraf and Kunst, Flore K.
    and Moritz, Alexander and Andler, Guillermo
    and Bergholtz, Emil J. and Bourennane, Mohamed},
  title = {Corner states of light in photonic waveguides},
  journal = {Nature Photonics},
  volume = {13},
  pages = {697--700},
  year = {2019},
  doi = {10.1038/s41566-019-0519-y}
}

@article{Schindler2018Bismuth,
  author = {Schindler, Frank and Wang, Zhijun
    and Vergniory, Maia G. and Cook, Ashley M.
    and Murani, Anil and Sengupta, Shamashis
    and Kasumov, Alik Yu. and Deblock, Richard
    and Jeon, Sangjun and Drozdov, Ilya
    and Bouchiat, H{\'e}l{\`e}ne and Gu{\'e}ron, Sophie
    and Yazdani, Ali and Bernevig, B. Andrei
    and Neupert, Titus},
  title = {Higher-order topology in bismuth},
  journal = {Nature Physics},
  volume = {14},
  pages = {918--924},
  year = {2018},
  doi = {10.1038/s41567-018-0224-7}
}

@article{Noguchi2021,
  author = {Noguchi, Ryo and Kuroda, Kenta and Zhang, Peng
    and Lin, Chun and Bareille, C{\'e}dric
    and Sakuragi, Shunsuke and Tanaka, Hiroaki
    and Kunisada, So and Kurokawa, Kifu
    and Yaji, Koichiro and Harasawa, Ayumi
    and Shin, Shik and Kondo, Takeshi},
  title = {Evidence for a higher-order topological insulator
    in a three-dimensional material built from van der Waals
    stacking of bismuth-halide chains},
  journal = {Nature Materials},
  volume = {20},
  pages = {473--479},
  year = {2021},
  doi = {10.1038/s41563-020-00871-7}
}

@article{Choi2020,
  author = {Choi, Yong-Bin and Xie, Yingming
    and Chen, Chui-Zhen and Park, Jinho
    and Song, Su-Beom and Yoon, Jiho
    and Kim, B. J. and Taniguchi, Takashi
    and Watanabe, Kenji and Kim, Jonghwan
    and Fong, Kin Chung and Ali, Mazhar N.
    and Law, Kam Tuen and Lee, Gil-Ho},
  title = {Evidence of higher-order topology in multilayer
    {WTe$_2$} from Josephson coupling through anisotropic
    hinge states},
  journal = {Nature Materials},
  volume = {19},
  pages = {974--979},
  year = {2020},
  doi = {10.1038/s41563-020-0721-9}
}

@article{Kang2019,
  title     = {Many-body order parameters for multipoles in solids},
  author    = {Kang, Byungmin and Shiozaki, Ken and Cho, Gil Young},
  journal   = {Physical Review B},
  volume    = {100},
  number    = {24},
  pages     = {245134},
  numpages  = {26},
  year      = {2019},
  month     = {Dec},
  publisher = {American Physical Society},
  doi       = {10.1103/PhysRevB.100.245134},
  url       = {https://link.aps.org/doi/10.1103/PhysRevB.100.245134}
}

@article{Ning2026,
  title = {Higher-order topological insulators in two-dimensional antiferromagnetic and altermagnetic chromium-based group-IV chalcogenides},
  author = {Ning, Ruo-Yu and Wang, Yong-Kun and Qian, Shifeng and Li, Si and Yang, Wen-Li},
  journal = {Phys. Rev. B},
  volume = {113},
  issue = {16},
  pages = {165114},
  numpages = {8},
  year = {2026},
  month = {Apr},
  publisher = {American Physical Society},
  doi = {10.1103/7dnk-crq7},
  url = {https://link.aps.org/doi/10.1103/7dnk-crq7}
}

@article{BenalcazarScience2017,
  author = {Benalcazar, Wladimir A. and Bernevig, B. Andrei and Hughes, Taylor L.},
  title = {Quantized electric multipole insulators},
  journal = {Science}, volume = {357}, pages = {61--66}, year = {2017},
  doi = {10.1126/science.aah6442}
}

@article{Urru2022,
  author = {Urru, Andrea and Spaldin, Nicola A.},
  title = {Magnetic octupole tensor decomposition and second-order magnetoelectric effect},
  journal = {Annals of Physics},
  volume = {447},
  pages = {168964},
  year = {2022},
  doi = {10.1016/j.aop.2022.168964}
}

@article{LinHughes2018,
  title = {Topological quadrupolar semimetals},
  author = {Lin, Mao and Hughes, Taylor L.},
  journal = {Phys. Rev. B},
  volume = {98},
  issue = {24},
  pages = {241103(R)},
  numpages = {5},
  year = {2018},
  month = {Dec},
  publisher = {American Physical Society},
  doi = {10.1103/PhysRevB.98.241103},
  url = {https://link.aps.org/doi/10.1103/PhysRevB.98.241103}
}

@misc{sup,
  note = {Supplementary Material link. Tight-binding and Density Functional Theory calculations, and discussion.}
}

@book{datta1997electronic,
  address={Cambridge},
  series={Cambridge studies in semiconductor physics and microelectronic engineering},
  title={Electronic transport in mesoscopic systems},
  author={Datta, Supriyo},
  year={1997},
  number={3},
  isbn = {9780521416047 9780521599436},
  doi={https://doi.org/10.1017/CBO9780511805776},
  url={https://doi.org/10.1017/CBO9780511805776},
  publisher={Cambridge University Press}
}

@article{BenalcazarPRB2017,
  author = {Benalcazar, Wladimir A. and Bernevig, B. Andrei and Hughes, Taylor L.},
  title = {Electric multipole moments, topological multipole moment pumping, and chiral hinge states in crystalline insulators},
  journal = {Phys. Rev. B}, volume = {96}, pages = {245115}, year = {2017},
  doi = {10.1103/PhysRevB.96.245115}
}

@article{Smejkal2022,
  author = {{\v S}mejkal, Libor and Sinova, Jairo and Jungwirth, Tom{\'a}{\v s}},
  title = {Beyond Conventional Ferromagnetism and Antiferromagnetism: A Phase with Nonrelativistic Spin and Crystal Rotation Symmetry},
  journal = {Phys. Rev. X}, volume = {12}, pages = {031042}, year = {2022},
  doi = {10.1103/PhysRevX.12.031042}
}

@article{Wheeler2019,
  author = {Wheeler, William A. and Wagner, Lucas K. and Hughes, Taylor L.},
  title = {Many-body electric multipole operators in extended systems},
  journal = {Phys. Rev. B}, volume = {100}, pages = {245135}, year = {2019},
  doi = {10.1103/PhysRevB.100.245135}
}

@article{Ono2019,
  author = {Ono, Seishiro and Trifunovic, Luka and Watanabe, Haruki},
  title = {Difficulties in operator-based formulation of the bulk quadrupole moment},
  journal = {Phys. Rev. B}, volume = {100}, pages = {245133}, year = {2019},
  doi = {10.1103/PhysRevB.100.245133}
}

@article{Fang2026,
  author = {Fang, Shibo and Yang, Zongmeng and Wang, Jianhua and
            Yang, Xingyue and Lu, Jing and Lee, Ching Hua and
            Wang, Xiaotian and Ang, Yee Sin},
  title = {One-dimensional electronics with edge states in two-dimensional altermagnets},
  journal = {Physical Review B},
  volume = {113},
  pages = {224407},
  year = {2026},
  doi = {10.1103/d1gz-fmwy}
}

@article{Bhowal2024,
  author = {Bhowal, Sayantika and Spaldin, Nicola A.},
  title = {Ferroically Ordered Magnetic Octupoles in {$d$}-Wave Altermagnets},
  journal = {Phys. Rev. X}, volume = {14}, pages = {011019}, year = {2024},
  doi = {10.1103/PhysRevX.14.011019}
}

@article{Li2024,
  author = {Li, Yu-Xuan and Liu, Yichen and Liu, Cheng-Cheng},
  title = {Creation and Manipulation of Higher-Order Topological States by Altermagnets},
  journal = {Phys. Rev. B}, volume = {109}, pages = {L201109}, year = {2024},
  doi = {10.1103/PhysRevB.109.L201109}
}

@article{Leeb2026,
  title = {Collinear $p$-Wave Magnetism and Hidden Orbital Ferrimagnetism},
  author = {Leeb, Valentin and Knolle, Johannes},
  journal = {Phys. Rev. Lett.},
  volume = {137},
  issue = {10},
  pages = {106701},
  numpages = {10},
  year = {2026},
  month = {Aug},
  publisher = {American Physical Society},
  doi = {10.1103/ydjj-6r9l},
  url = {https://link.aps.org/doi/10.1103/ydjj-6r9l}
}

@article{Liu2026,
  title = {Second-order topological insulator induced by compensated altermagnetism without bulk spin splitting},
  author = {Liu, Lizhou and Sun, Qing-Feng and Zhang, Ying-Tao},
  journal = {Phys. Rev. B},
  volume = {114},
  issue = {4},
  pages = {045416},
  numpages = {9},
  year = {2026},
  month = {Jul},
  publisher = {American Physical Society},
  doi = {10.1103/7q2z-317r},
  url = {https://link.aps.org/doi/10.1103/7q2z-317r}
}

@article{Yang2025,
  author = {Yang, Ning-Jing and Huang, Zhigao and Zhang, Jian-Min},
  title = {Spin-Selective Second-Order Topological Insulators Enabling Cornertronics in Two-Dimensional Altermagnets},
  journal = {Nano Letters}, volume = {25}, pages = {15495--15500}, year = {2025},
  doi = {10.1021/acs.nanolett.5c03191}
}

@article{Reimers2024,
  title = {Direct observation of altermagnetic band splitting in CrSb thin films},
  author = {Reimers, Sonka and Odenbreit, Lukas and {\v{S}}mejkal, Libor and Strocov, Vladimir N. and Constantinou, Procopios and Hellenes, Anna B. and Jaeschke Ubiergo, Rodrigo and Campos, Warlley H. and Bharadwaj, Venkata K. and Chakraborty, Atasi and Denneulin, Thibaud and Shi, Wen and Dunin-Borkowski, Rafal E. and Das, Suvadip and Kl{\"a}ui, Mathias and Sinova, Jairo and Jourdan, Martin},
  journal = {Nature Communications},
  volume = {15},
  number = {1},
  pages = {2116},
  year = {2024},
  doi = {10.1038/s41467-024-46476-5},
  url = {https://doi.org/10.1038/s41467-024-46476-5}
}

@article{Krempasky2024,
  author  = {Krempask{\'y}, J. and {\v S}mejkal, L. and D'Souza, S. W.
             and Hajlaoui, M. and Springholz, G. and Uhl{\'i}{\v r}ov{\'a}, K.
             and Alarab, F. and Constantinou, P. C. and Strocov, V.
             and Usanov, D. and Pudelko, W. R. and Gonz{\'a}lez-Hern{\'a}ndez, R.
             and Birk Hellenes, A. and Jansa, Z. and Reichlov{\'a}, H.
             and {\v S}ob{\'a}{\v n}, Z. and Gonzalez Betancourt, R. D.
             and Wadley, P. and Sinova, J. and Kriegner, D. and Min{\'a}r, J.
             and Dil, J. H. and Jungwirth, T.},
  title   = {Altermagnetic lifting of {Kramers} spin degeneracy},
  journal = {Nature},
  volume  = {626},
  pages   = {517--522},
  year    = {2024},
  doi     = {10.1038/s41586-023-06907-7}
}

@article{Kehan2025,
  title = {Altermagnetism and higher-order topological states in bilayer Chern insulators},
  author = {Liu, Kehan and Zhao, Mingwen},
  journal = {Phys. Rev. B},
  volume = {112},
  issue = {24},
  pages = {L241405},
  numpages = {8},
  year = {2025},
  month = {Dec},
  publisher = {American Physical Society},
  doi = {10.1103/xyjn-8dqk},
  url = {https://link.aps.org/doi/10.1103/xyjn-8dqk}
}

@article{Misawa2026,
  author  = {Misawa, Ryo and Oiwa, Rikuto and Kitou, Shunsuke and Miki, Tatsuya and Ezawa, Motohiko and Yun, Weiyi and Yamada, Rinsuke and Koyama, Chihaya and Velamaz{\'a}n, J. Alberto Rodr{\'i}guez and Nakano, Ryota and Kolincio, Kamil K. and Qureshi, Navid and Zhakina, Elina and Nakamura, Yuiga and Masell, Jan and Birch, Max T. and Belopolski, Ilya and Arima, Taka-hisa and Nomura, Yusuke and Hayami, Satoru and Hirschberger, Max},
  title   = {Electric and magnetic multipoles in g-wave altermagnet {CrSb}},
  journal = {Nature},
  year    = {2026},
  month   = dec,
  volume  = {660},
  number  = {8144},
  pages   = {387--392},
  issn    = {1476-4687},
  doi     = {10.1038/s41586-026-11344-3},
  url     = {https://doi.org/10.1038/s41586-026-11344-3}
}

@article{Gong2024,
  author  = {Gong, Jialin and Wang, Yang and Han, Yilin and Cheng, Zhenxiang
             and Wang, Xiaotian and Yu, Zhi-Ming and Yao, Yugui},
  title   = {Hidden Real Topology and Unusual Magnetoelectric Responses
             in Two-Dimensional Antiferromagnets},
  journal = {Adv. Mater.},
  volume  = {36},
  number  = {29},
  pages   = {2402232},
  year    = {2024},
  doi     = {10.1002/adma.202402232}
}

@article{Yang2023Wannier,
  title = {Wannier topology and quadrupole moments for a generalized Benalcazar-Bernevig-Hughes model},
  author = {Yang, Liu and Principi, Alessandro and Walet, Niels R.},
  journal = {Phys. Rev. B},
  volume = {107},
  issue = {7},
  pages = {075413},
  numpages = {8},
  year = {2023},
  month = {Feb},
  publisher = {American Physical Society},
  doi = {10.1103/PhysRevB.107.075413},
  url = {https://link.aps.org/doi/10.1103/PhysRevB.107.075413}
}

@article{SatoHayami2026,
  author  = {Sato, Takumi and Hayami, Satoru},
  title   = {Quantum theory of magnetic octupole in periodic crystals
             and application to {$d$}-wave altermagnets},
  journal = {npj Quantum Mater.},
  volume  = {11},
  pages   = {32},
  year    = {2026},
  doi     = {10.1038/s41535-026-00865-9}
}

@article{Huo2026,
  title = {Higher-order topology induced by altermagnetism in quasicrystals},
  author = {Huo, Xingmin and Zhu, Xingchuan and Ma, Xingyu and Feng, Shiping and Guo, Huaiming},
  journal = {Phys. Rev. B},
  volume = {114},
  issue = {26},
  pages = {264428},
  numpages = {10},
  year = {2026},
  month = {Nov},
  publisher = {American Physical Society},
  doi = {10.1103/3c12-qwgl},
  url = {https://link.aps.org/doi/10.1103/3c12-qwgl}
}

@article{Li2025,
  title = {Altermagnetism and strain induced altermagnetic transition in Cairo pentagonal monolayer},
  author = {Li, Shuyi and Zhang, Yu and Bahri, Adrian and Zhang, Xiaoliang and Jia, Chunjing},
  journal = {npj Quantum Materials},
  volume = {10},
  number = {1},
  pages = {83},
  year = {2025},
  doi = {10.1038/s41535-025-00793-0},
  url = {https://doi.org/10.1038/s41535-025-00793-0}
}

@article{Libor2022,
  title = {Emerging Research Landscape of Altermagnetism},
  author = {{\ifmmode \check{S}\else \v{S}\fi{}}mejkal, Libor and Sinova, Jairo and Jungwirth, Tomas},
  journal = {Phys. Rev. X},
  volume = {12},
  issue = {4},
  pages = {040501},
  numpages = {27},
  year = {2022},
  month = {Dec},
  publisher = {American Physical Society},
  doi = {10.1103/PhysRevX.12.040501},
  url = {https://link.aps.org/doi/10.1103/PhysRevX.12.040501}
}

@article{Tamang2025,
  title = {Altermagnetism and Altermagnets: A Brief Review},
  author = {Tamang, Rupam and Gurung, Shivraj and Rai, Dibya Prakash and Brahimi, Samy and Lounis, Samir},
  journal = {Symmetry},
  volume = {17},
  number = {3},
  pages = {373},
  year = {2025},
  doi = {10.3390/sym17030373}
}

@article{Roig2024,
  author  = {Roig, Merc{\`e} and Kreisel, Andreas and Yu, Yue
             and Andersen, Brian M. and Agterberg, Daniel F.},
  title   = {Minimal models for altermagnetism},
  journal = {Phys. Rev. B},
  volume  = {110},
  pages   = {144412},
  year    = {2024},
  doi     = {10.1103/PhysRevB.110.144412}
}

@article{Peterson2018,
  author = {Peterson, Christopher W. and Benalcazar, Wladimir A.
            and Hughes, Taylor L. and Bahl, Gaurav},
  title = {A quantized microwave quadrupole insulator with
           topologically protected corner states},
  journal = {Nature},
  volume = {555},
  pages = {346--350},
  year = {2018},
  doi = {10.1038/nature25777}
}

@article{SerraGarcia2019,
  author = {Serra-Garcia, Marc and S{\"u}sstrunk, Roman
            and Huber, Sebastian D.},
  title = {Observation of quadrupole transitions and edge mode
           topology in an {LC} circuit network},
  journal = {Phys. Rev. B},
  volume = {99},
  pages = {020304},
  year = {2019},
  doi = {10.1103/PhysRevB.99.020304}
}

@article{Zak1989,
  author  = {Zak, J.},
  title   = {Berry's phase for energy bands in solids},
  journal = {Phys. Rev. Lett.},
  volume  = {62},
  pages   = {2747--2750},
  year    = {1989},
  doi     = {10.1103/PhysRevLett.62.2747}
}

@article{Schindler2018,
  author = {Schindler, Frank and Cook, Ashley M. and Vergniory, Maia G. and Wang, Zhijun and Parkin, Stuart S. P. and Bernevig, B. Andrei and Neupert, Titus},
  title = {Higher-order topological insulators},
  journal = {Science Advances}, volume = {4}, pages = {eaat0346}, year = {2018},
  doi = {10.1126/sciadv.aat0346}
}

@article{Resta1998,
  title = {Quantum-Mechanical Position Operator in Extended Systems},
  author = {Resta, Raffaele},
  journal = {Phys. Rev. Lett.},
  volume = {80},
  issue = {9},
  pages = {1800--1803},
  numpages = {0},
  year = {1998},
  month = {Mar},
  publisher = {American Physical Society},
  doi = {10.1103/PhysRevLett.80.1800},
  url = {https://link.aps.org/doi/10.1103/PhysRevLett.80.1800}
}

@article{He2025,
title = {Cell-dependent higher-order topological charge in altermagnetic $\beta$-Mn$O_2$},
journal = {Fundamental Research},
year = {2025},
issn = {2667-3258},
doi = {https://doi.org/10.1016/j.fmre.2025.09.005},
url = {https://www.sciencedirect.com/science/article/pii/S2667325825004728},
author = {Tingli He and Yang Wang and Yilin Han and Run-Wu Zhang and ZhenHua Li and Zhi-Ming Yu and Yugui Yao}
}

@article{Peduto1991RSLMTO,
  author = {Peduto, Pascoal R. and Frota-Pess{\^o}a, Sonia and Methfessel, Michael S.},
  title = {First-principles linear muffin-tin orbital atomic-sphere approximation calculations in real space},
  journal = {Physical Review B},
  volume = {44},
  number = {24},
  pages = {13283--13290},
  year = {1991},
  doi = {10.1103/PhysRevB.44.13283}
}

@article{Perdew1996PBE,
  author = {Perdew, John P. and Burke, Kieron and Ernzerhof, Matthias},
  title = {Generalized Gradient Approximation Made Simple},
  journal = {Physical Review Letters},
  volume = {77},
  number = {18},
  pages = {3865--3868},
  year = {1996},
  doi = {10.1103/PhysRevLett.77.3865}
}

@article{FrotaPessoa2004SOC,
  author = {Frota-Pess{\^o}a, S.},
  title = {Magnetic behavior of {$3d$} impurities in {Cu}, {Ag}, and {Au}: First-principles calculations of orbital moments},
  journal = {Physical Review B},
  volume = {69},
  number = {10},
  pages = {104401},
  year = {2004},
  doi = {10.1103/PhysRevB.69.104401}
}

@article{Turek2002LMTO,
  author = {Turek, I. and Kudrnovsk{\'y}, J. and Drchal, V. and Szunyogh, L. and Weinberger, P.},
  title = {Interatomic electron transport by semiempirical and ab initio tight-binding approaches},
  journal = {Physical Review B},
  volume = {65},
  number = {12},
  pages = {125101},
  year = {2002},
  doi = {10.1103/PhysRevB.65.125101}
}

@article{Liechtenstein1995LDAU,
  author = {Liechtenstein, A. I. and Anisimov, V. I. and Zaanen, J.},
  title = {Density-functional theory and strong interactions: Orbital ordering in {Mott-Hubbard} insulators},
  journal = {Physical Review B},
  volume = {52},
  number = {8},
  pages = {R5467--R5470},
  year = {1995},
  doi = {10.1103/PhysRevB.52.R5467}
}

@article{Cardias2026Chebyshev,
  author = {Cardias, Ramon and Strand, Hugo U. R. and Bergman, Anders and Klautau, A. B. and Rappoport, Tatiana G.},
  title = {Real-space first-principles approach to orbitronic phenomena in metallic multilayers},
  journal = {Communications Physics},
  volume = {9},
  pages = {203},
  year = {2026},
  doi = {10.1038/s42005-026-02609-4}
}

%

\vskip 1cm
{\centering
\large \bf End Matter \par}
\par\noindent\rule{\linewidth}{0.2pt}\par
\vskip 1cm

\textcolor{blue}{\textit{Spin-resolved hinge states.---}} We stack $L_z$ altermagnetic BBH flakes along $z$, with open boundaries in all three directions. Each layer contains $N_x\times N_y$ unit cells with the spin-dependent hopping anisotropy introduced in the main text. For each spin sector, the finite-stack Hamiltonian reads
\begin{equation}
\begin{aligned}
H_{\mathrm{3D}}^\sigma={}&\sum_{\ell=1}^{L_z}\mathbf{c}_{\ell\sigma}^\dagger h^\sigma\mathbf{c}_{\ell\sigma}+\sum_{\ell=1}^{L_z-1}\left(\mathbf{c}_{\ell+1,\sigma}^\dagger T_z\mathbf{c}_{\ell\sigma}+\mathrm{H.c.}\right),
\end{aligned}
\label{eq_finitestack}
\end{equation}
where $h^\sigma$ denotes the finite Hamiltonian of an individual layer, including the staggered exchange term $\sigma mM$. The spin-independent interlayer hopping is given by $T_z=-t_zI_{N_xN_y}\otimes(\Gamma_4+\Gamma_2)$ \cite{LinHughes2018}. This coupling connects different orbitals within vertically aligned unit cells, following the intracell BBH hopping pattern. At $m=0$, it preserves chiral symmetry and the BBH reflections, retaining protected hinge states in each conserved spin sector for the parameters considered.
Figure~\ref{fig_3dfinite}(a) shows hinge-, surface-, and bulk-localized states in the chiral limit. The coupling between layers extends the zero-dimensional corner modes into one-dimensional hinge states, forming $8L_z$ near-zero-energy hinge states. Their spatial distribution is concentrated along the four vertical hinges, with approximately balanced spin contributions, as shown in the upper panel of Fig.~\ref{fig_3dfinite}(b). Conversely, the surface states near $E=-\lambda$ exhibit a pronounced spin polarization, with opposite spin projections dominating adjacent side faces [lower panel of Fig.~\ref{fig_3dfinite}(b)]. This behavior directly extends the coexistence of spin-balanced corners and spin-polarized edges observed in the two-dimensional model.
Introducing a finite staggered exchange term splits the hinge states into two groups of $4L_z$ states near $E=\pm m$, separated by an energy gap of approximately $2|m|$ [Fig.~\ref{fig_3dfinite}(c)]. As illustrated in the upper panel of Fig.~\ref{fig_3dfinite}(d), the hinge states at $E=-m$ become strongly spin polarized, with diagonally opposite hinges hosting the same spin projection and adjacent hinges carrying opposite polarizations. Meanwhile, the surface states keep their oriented spin polarization [lower panel of Fig.~\ref{fig_3dfinite}(d)]. Thus, the staggered exchange term promotes spin-selective hinge localization while preserving the compensated magnetic configuration. This connects the spin-polarized corner and edge states of the two-dimensional quadrupole insulator to the hinge and surface states of its three-dimensional extension.

\begin{figure}[h]
\centering
\includegraphics[width=0.85\linewidth]{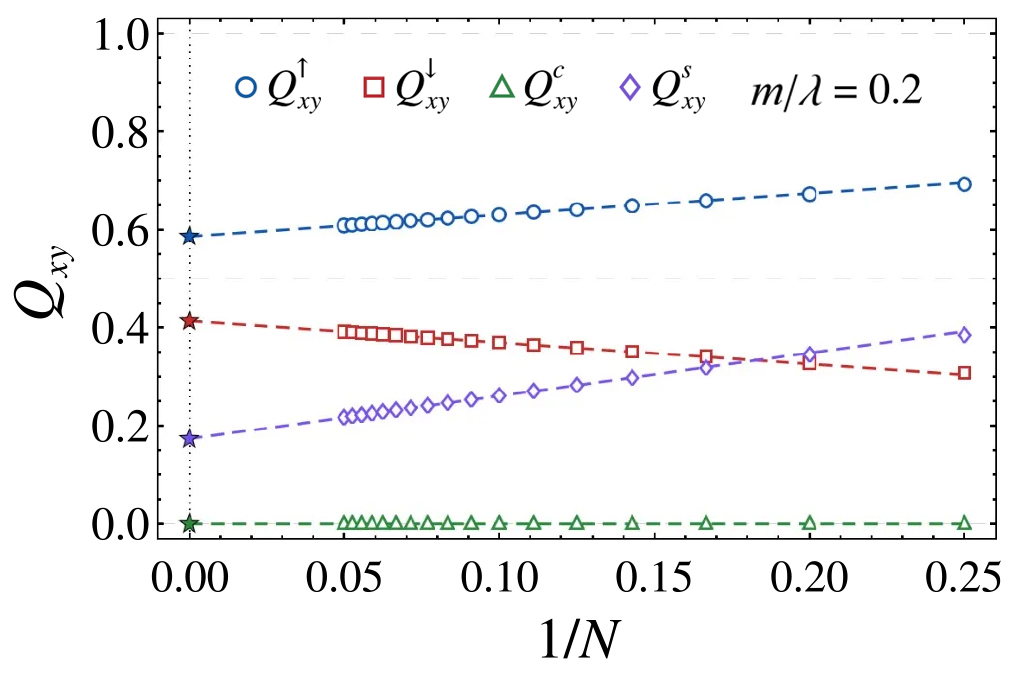}
\caption{Spin-sector and charge quadrupoles, and magnetic octupole characterized by $Q_{xy}^{s}$, modulo unity. Finite-size scaling at $m=0.2\lambda$. Dashed lines indicate linear fits and stars denote the extrapolated $N\rightarrow\infty$ values. Parameters are $\gamma_0=0.2\lambda$, $\delta\gamma=0.1\lambda$.}
\label{qxyfig}
\end{figure}

\textcolor{blue}{\textit{Real-space quadrupole moments in the thermodynamic limit.---}}\label{sec:resta}
We evaluate the quadrupole moments on square lattices with $L_x=L_y=N$ and open boundaries, extrapolating to $N\rightarrow\infty$ as shown in the main text. For a particular choice, the fit at $m/\lambda=0.2$ is shown in Fig.~\ref{qxyfig}, whereas $Q_{xy}^{\uparrow}\simeq0.59$ and $Q_{xy}^{\downarrow}\simeq0.41$, resulting in $Q_{xy}^{c}\equiv0$ and $Q_{xy}^{s}\simeq0.18$. Repeating the extrapolation for other $m$ yields the Fig.~\ref{fig2}(e) in the main text. At $m=0$, both spin sectors exhibit quantized quadrupole moments $Q_{xy}^{\uparrow}=Q_{xy}^{\downarrow}=1/2$, yielding $Q_{xy}^{c}=Q_{xy}^{s}=0$ $(m)\pmod{1}$. A finite staggered exchange term breaks chiral symmetry and shifts the spin-resolved moments in opposite directions, satisfying $Q_{xy}^{\downarrow}=1-Q_{xy}^{\uparrow}$. Consequently, $Q_{xy}^{c}$ remains trivial $(m)\pmod{1}$, whereas $Q_{xy}^{s}=2Q_{xy}^{\uparrow}$ acquires a finite, nonquantized value without closing the bulk gap. Reversing $m$ exchanges the spin contributions, yielding $Q_{xy}^{s}(-m)=-Q_{xy}^{s}(m)\pmod{1}$. The apparent discontinuity at $m=0$ reflects the modulo-one representation.

These results indicate that the magnetic octupole survives in the thermodynamic limit. Despite the vanishing charge quadrupole, spatially separated spin-polarized corner states persist, as shown in Fig.~\ref{fig2}(d). Given the subtleties in interpreting the generalized Resta operator as a bulk multipole moment \cite{Ono2019}, we regard $Q_{xy}^{s}$ as a nonquantized real-space characterization of the magnetic octupolar texture.

\textcolor{blue}{\textit{Rotation of the edge spin polarization.---}} We model the rotated edge spin texture of Mn$_2$F$_2$ through a phenomenological angle-dependent modulation of the intracell anisotropy $\delta\gamma$ introduced in the main text.

\begin{figure}[h]
    \centering
    \includegraphics[width=0.85\linewidth]{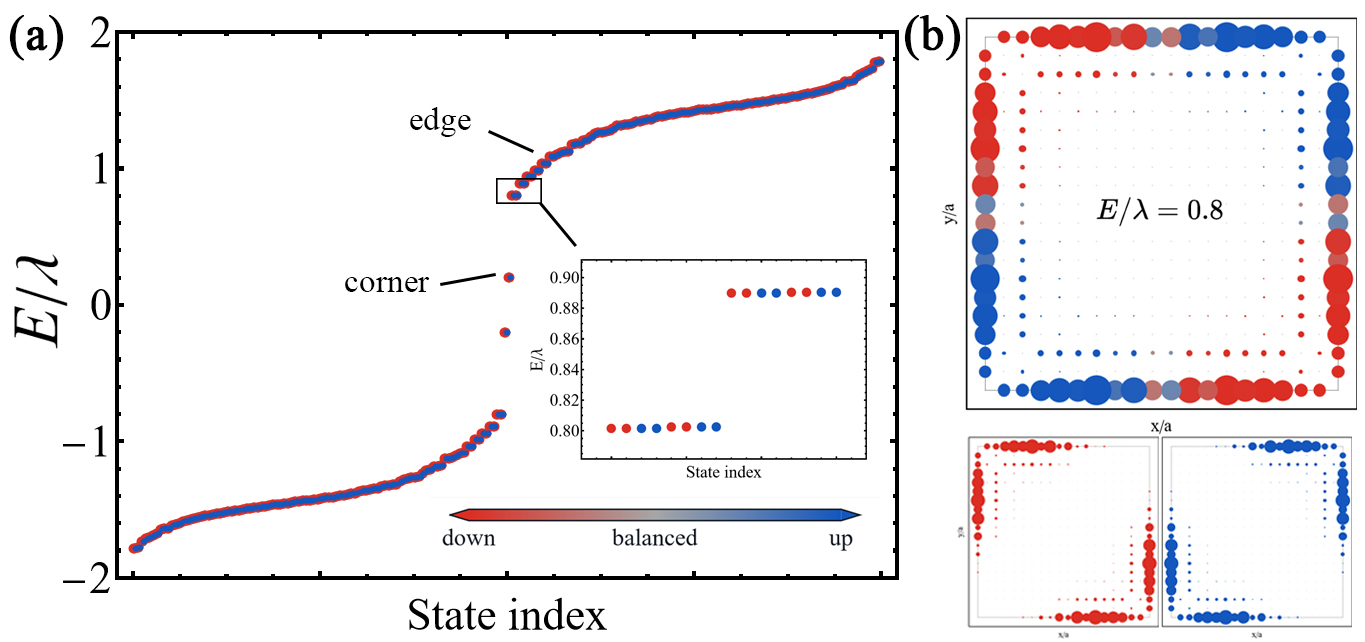}
    \caption{Rotation of the edge spin texture at $\theta=\pi/4$. (a) Spin-resolved finite-flake spectrum, with corner levels and edge levels indicated. The box selects the edge multiplet displayed in (b). (b) Combined (top) and spin-resolved (bottom) spatial weights. Blue and red denote spin-up and spin-down contributions, respectively; gray indicates equal local contributions. Parameters: $\gamma_0=m=0.2$, $\delta \gamma=0.10$, and $\lambda_x=\lambda_y=1.0$.}
    \label{fig_rotated}
\end{figure}

The couplings become $\gamma_{x,y}^\sigma(c,\theta)
=\gamma_0+\sigma\delta\gamma_{x,y}(c,\theta),$ with 
$\delta\gamma_{x,y}(c,\theta)
=\delta\gamma\left[\pm\cos2\theta+f_c\sin2\theta\right]$, 
where the upper (lower) sign corresponds to $x$ ($y$). The spatial factor is $f_c=\frac{2x_cy_c}{x_c^2+y_c^2}, $where $(x_c,y_c)$ are the cell coordinates measured from the flake center. We set $f_c=0$ at the origin. All other parameters and the geometry remain unchanged. At $\theta=0$, the original spin-swapped BBH model is recovered exactly. At $\theta=\pi/4$, the couplings satisfy $\gamma_x^\sigma=\gamma_y^\sigma=\gamma_0+\sigma\delta\gamma f_c$, producing opposite hopping contrasts in the upper-right/lower-left and upper-left/lower-right quadrants and redistributing the spin-resolved edge weight [Fig.~\ref{fig_rotated}]. The corner states retain their spatial configuration, whereas edge and other states respond to the modulation, as in Mn$_2$F$_2$. This construction provides a phenomenological description of the spatial polarization pattern found in the DFT calculation.

\textcolor{blue}{\textit{First-principles calculations.---}}\label{sec:rslmto}
The electronic structure of periodic monolayer Mn$_2$F$_2$ was calculated using the real-space linear muffin-tin orbital method within the atomic-sphere approximation (RS-LMTO-ASA)~\cite{Peduto1991RSLMTO}. We used the Perdew--Burke--Ernzerhof functional~\cite{Perdew1996PBE}, an $spd$ basis, spin--orbit coupling~\cite{FrotaPessoa2004SOC}, and a Hubbard correction on Mn $3d$ states with $U=4$~eV and $J=0$. The Mn moments were antiparallel along the layer normal. The lattice parameter was $a=b=3.9547$~\AA{}, with in-plane periodic boundary conditions. Self-consistency was achieved directly in real space using the Chebyshev recursion implemented in RS-LMTO-ASA~\cite{Cardias2026Chebyshev}.

The second-order LMTO contribution~\cite{Turek2002LMTO} and the on-site and combined-correction terms were assembled as
\begin{equation}
\begin{aligned}
h^\alpha &= C^\alpha-E_\nu
 +(\Delta^\alpha)^{1/2}S^\alpha(\Delta^\alpha)^{1/2},\\
H_{\mathrm{eff}} &= E_\nu+h^\alpha-h^\alpha o^\alpha h^\alpha\\
&\quad +V_U+H_{\mathrm{SO}}+H_{\mathrm{CC}}^{(W)}.
\end{aligned}
\label{eq:mn2f2-lmto}
\end{equation}
Here $\alpha$ denotes the screened LMTO representation; $C^\alpha$, $\Delta^\alpha$, and $E_\nu$ are the band-center, bandwidth, and linearization-energy parameters, respectively. $S^\alpha$ is the screened structure-constant matrix and $o^\alpha$ the local LMTO linearization parameter. $V_U$ and $H_{\mathrm{SO}}$ are the on-site Hubbard and spin--orbit matrices.

With fully localized limit double counting~\cite{Liechtenstein1995LDAU}, the $J=0$ Hubbard correction is
\begin{equation}
\begin{aligned}
E_U &= \frac{U}{2}\sum_{I\in\mathrm{Mn}}
\operatorname{Tr}\!\left[n_I(\mathbf{1}-n_I)\right],\\
V_{U,I} &= U\left(\tfrac12\mathbf{1}-n_I\right),
\end{aligned}
\label{eq:mn2f2-hubbard}
\end{equation}
where $n_I$ is the Mn $3d$ spinor occupation matrix and the trace includes orbital and spin indices. In the combined-correction matrix $H_{\mathrm{CC}}^{(W)}$, $W$ denotes complete-cell cutoff weights averaged over the four $C_4$ spatial rotations, with a nominal radius of $15$~\AA{}.

For the Chebyshev recursion, $\widetilde H=(H_{\mathrm{eff}}-E_c\mathbf{1})/E_s$, where the energy shift $E_c$ and scale $E_s>0$ map the spectrum inside $(-1,1)$. The polynomials obey
\begin{equation}
\begin{aligned}
T_0(\widetilde H)&=\mathbf{1},\qquad T_1(\widetilde H)=\widetilde H,\\
T_{n+1}(\widetilde H)&=2\widetilde H T_n(\widetilde H)-T_{n-1}(\widetilde H).
\end{aligned}
\label{eq:mn2f2-chebyshev}
\end{equation}
The local spectral moments $\mu_{nq}=\langle q|T_n(\widetilde H)|q\rangle$, with $|q\rangle$ a localized spin-orbital, were used to reconstruct the local density of states and update the electronic occupations and potential parameters.  A total of 402 Chebyshev moments were used.


\onecolumngrid
\renewcommand{\thefigure}{S\arabic{figure}}
\renewcommand{\theequation}{S\arabic{equation}}
\renewcommand{\thetable}{S\arabic{table}}

\setcounter{figure}{0}
\setcounter{equation}{0}
\setcounter{table}{0}

\newpage
\vskip 1cm
{\centering
\large \bf Supplementary Material for ``From quadrupole topology to magnetic octupoles in altermagnets''\par}
\vskip 1cm

\section{Spin-polarized nanoribbon edges}
We investigate the orientation dependence of the spin-resolved edge spectrum and its transport consequences in the altermagnetic BBH model. We consider a nanoribbon with periodic boundary conditions along $x$ and open boundaries along $y$. The Hamiltonian of each spin sector can be decomposed as
\begin{equation}
H^\sigma=H_x^\sigma+H_y^\sigma+\sigma mM,
\end{equation}
where $H_x^\sigma$ and $H_y^\sigma$ contain the hopping contributions along the corresponding spatial directions. The edge dispersion is
\begin{equation}
E_{\mathrm{edge},x,\pm}^\sigma(k_x)=\pm\sqrt{(\gamma_x^\sigma)^2+\lambda_x^2+2\gamma_x^\sigma\lambda_x\cos k_x+m^2}.
\label{eq:edge_dispersion_x}
\end{equation}
For positive hopping amplitudes, the minimum energy separation occurs at $k_x=\pi$. Taking $\lambda_x=\lambda_y=\lambda$ and substituting the spin-dependent intracell hoppings, we obtain
\begin{align}
\Delta_{\mathrm{1D},x}^{\uparrow}&=2\sqrt{(\lambda-\gamma_0-\delta\gamma)^2+m^2} \ , \ 
\Delta_{\mathrm{1D},y}^{\uparrow}=2\sqrt{(\lambda-\gamma_0+\delta\gamma)^2+m^2}
\label{eq:gap_x_up}\\
\Delta_{\mathrm{1D},x}^{\downarrow}&=2\sqrt{(\lambda-\gamma_0+\delta\gamma)^2+m^2} \ , \
\Delta_{\mathrm{1D},y}^{\downarrow}=2\sqrt{(\lambda-\gamma_0-\delta\gamma)^2+m^2}. \label{eq:gap_x_down}
\end{align}
These expressions describe the spin-resolved edge gaps whenever the corresponding transverse localization condition is satisfied. For a nanoribbon periodic along $y$ and open along $x$, the transverse localization condition becomes $|\gamma_x^\sigma|<\lambda$, while the edge dispersion is determined by $q_y^\sigma$. Thus, the spin-dependent interchange of the intracell hopping amplitudes imposes the relations $\Delta_{\mathrm{1D},x}^{\uparrow}=\Delta_{\mathrm{1D},y}^{\downarrow},$ and $
\Delta_{\mathrm{1D},x}^{\downarrow}=\Delta_{\mathrm{1D},y}^{\uparrow}$. Thus, a $90^\circ$ rotation of the nanoribbon exchanges the spin-resolved edge dispersions and their corresponding localization conditions. Whenever the spin-up sector exhibits a smaller edge gap along $x$, the spin-down sector exhibits the same smaller gap along $y$, and vice versa. This correspondence provides an analytical description of the orientation-dependent spin selectivity of the boundary states.

\begin{figure}[h]
\centering
\includegraphics[width=0.8\linewidth]{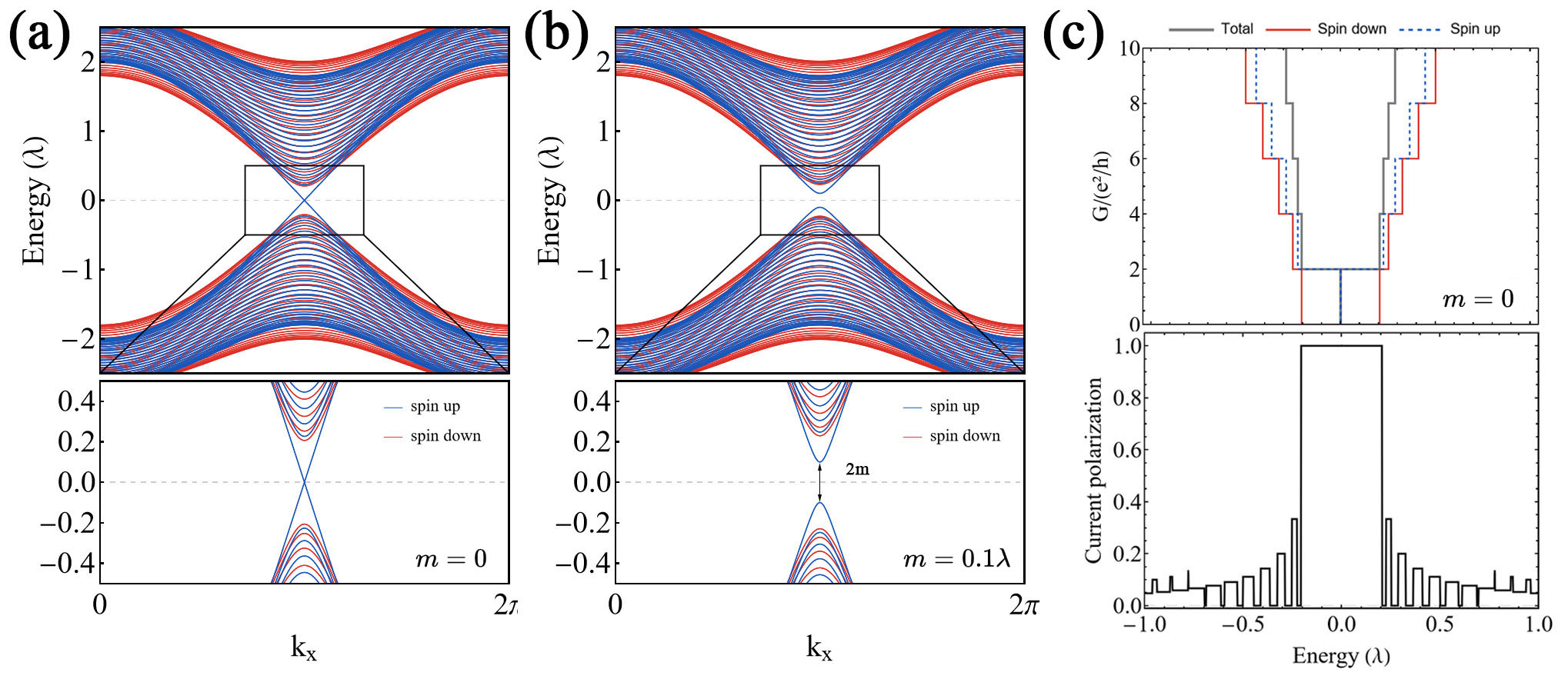}
\caption{Spin-resolved spectrum and quantum transport of a nanoribbon periodic along $x$ for $\gamma_0=0.9\lambda$ and $\delta\gamma=0.1\lambda$. (a),(b) Band structures for $m=0$ and $m=0.1\lambda$, respectively. Lower panels magnify the low-energy spectrum, highlighting the opening of an edge gap $2|m|$. (c) Total and spin-resolved conductances (upper panel) and current polarization (lower panel) for $m=0$. Blue and red curves denote spin-up and spin-down contributions, respectively.}
\label{fignanoribbon}
\end{figure}

This directional dependence becomes particularly evident at the boundary transition $\gamma_0=\lambda-\delta\gamma$. For $\gamma_0=0.9\lambda$ and $\delta\gamma=0.1\lambda$, the intracell hopping amplitudes satisfy $\gamma_x^\uparrow=\gamma_y^\downarrow=\lambda,\
\gamma_y^\uparrow=\gamma_x^\downarrow=0.8\lambda$. For a ribbon periodic along $x$, the spin-up sector keeps its transverse localization, while its longitudinal hopping amplitude reaches the critical value $\gamma_x^\uparrow=\lambda$. Consequently, the spin-up edge gap reduces to $\Delta_{\mathrm{1D},x}^{\uparrow}=2|m|$. Simultaneously, the spin-down sector reaches the transverse delocalization condition $\gamma_y^\downarrow=\lambda$, and its edge states merge with the projected bulk continuum. In the chiral-symmetric limit, the spin-up edge bands cross at $k_x=\pi$ [Fig.~\ref{fignanoribbon}(a)], while the two-dimensional bulk keeps a finite energy gap, $\Delta_{\mathrm{2D}}=2\sqrt{4\delta\gamma^2+m^2}$. For $m=0$, this yields $\Delta_{\mathrm{2D}}=0.4\lambda$, allowing fully spin-polarized edge transport within the bulk gap. Introducing a finite staggered exchange term $m=0.1\lambda$ opens an edge gap of $0.2\lambda$, as shown in Fig.~\ref{fignanoribbon}(b), while preserving the transverse localization of the spin-up sector.

To investigate the transport signatures of these spin-selective edge states, we employ the Landauer formalism. Since spin is conserved, the Hamiltonian and electrode self-energies separate into independent spin-up and spin-down blocks. The transmission function of each spin sector is given by \cite{datta1997electronic}
\begin{equation}
\mathcal{T}_{\sigma}(E)=\mathrm{Tr}\left[\Gamma_{L\sigma}(E)\mathcal{G}_{\sigma}(E)\Gamma_{R\sigma}(E)\mathcal{G}_{\sigma}^{\dagger}(E)\right],
\end{equation}
where $\Gamma_{\alpha\sigma}=i(\Sigma_{\alpha\sigma}-\Sigma_{\alpha\sigma}^{\dagger})$ and $\mathcal{G}_{\sigma}(E)$ is the retarded Green's function of the scattering region. At zero temperature, the total conductance reads
\begin{equation}
G(E_F)=\frac{e^2}{h}\left[\mathcal{T}_{\uparrow}(E_F)+\mathcal{T}_{\downarrow}(E_F)\right].
\end{equation}
The current polarization is evaluated as
\begin{equation}
P(E)=\frac{\mathcal{T}_{\uparrow}(E)-\mathcal{T}_{\downarrow}(E)}{\mathcal{T}_{\uparrow}(E)+\mathcal{T}_{\downarrow}(E)}.
\label{eq:current_polarization}
\end{equation}
Here, $P=+1$ ($P=-1$) denotes fully spin-up (spin-down) polarized transport, while $P=0$ corresponds to equal conducting contributions from both spin sectors. The polarization is undefined whenever both transmissions vanish.

For a pristine nanoribbon connected to identical semi-infinite leads, each propagating mode is perfectly transmitted, resulting in quantized conductance plateaus. As shown in Fig.~\ref{fignanoribbon}(c), the conductance within the bulk gap reaches $2e^2/h$, originating from the two spin-up conducting channels associated with the opposite horizontal boundaries. Accordingly, the current polarization reaches $P_x=+1$ within the energy window $|E|<0.2\lambda$. Outside this window, additional propagating channels become available, producing abrupt variations in the current polarization.

Finally, the combined spin and spatial rotation symmetry relates the transmission functions of perpendicular nanoribbons according to
\begin{equation}
\mathcal{T}_{x}^{\uparrow}(E)=\mathcal{T}_{y}^{\downarrow}(E), \qquad \mathcal{T}_{x}^{\downarrow}(E)=\mathcal{T}_{y}^{\uparrow}(E).
\end{equation}
For symmetry-related ribbon and electrode geometries, these relations imply
\begin{equation}
 G_x(E)=G_y(E),\qquad P_x(E)=-P_y(E). 
\label{eq:polarization_rotation}
\end{equation}
Hence, rotating the transport direction by $90^\circ$ reverses the current spin polarization while preserving the total conductance, providing a mechanism for orientation-controlled spin filtering in a magnetically compensated system.

\section{Diamond-shaped square lattice}

\begin{figure}[h]
\centering
\includegraphics[width=0.9\textwidth]{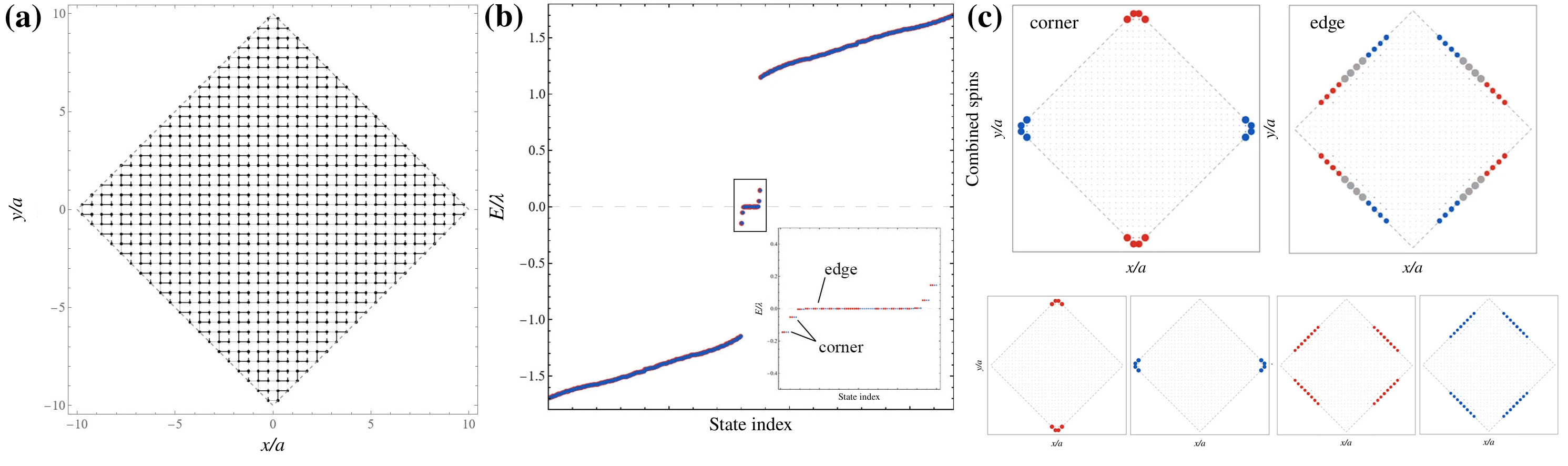}
\caption{Boundary states of the diamond-shaped spinful BBH lattice. (a) Real-space geometry obtained by a direct diamond cut of the square lattice. (b) Energy spectrum with an enlarged view of the low-energy edge and corner states (inset). (c) Spin-resolved LDOS of representative corner (left) and edge (right) states. The rows display the combined, spin-down, and spin-up contributions, respectively. Disk sizes represent the local spectral weight, while blue, red, and gray indicate spin-up, spin-down, and balanced contributions, respectively. Parameters are $\gamma_0=0.2\lambda$ and $\delta\gamma=0.1\lambda$.}
\label{fig:basic_diamond}
\end{figure}

To investigate the influence of microscopic boundary termination on the spin polarization of higher-order boundary states, we consider a direct diamond-shaped cut of the altermagnetic BBH lattice in the chiral limit ($m=0$), with $\gamma_0=0.2\lambda$ and $\delta\gamma=0.1\lambda$. As illustrated in Fig.~\ref{fig:basic_diamond}(a), the diagonal cut produces staircase-like boundaries composed of alternating horizontal and vertical segments, while the four tips retain locally square-shaped terminations. This construction modifies the microscopic connectivity of the boundary orbitals while preserving the chiral symmetry of the Hamiltonian. The resulting energy spectrum, shown in Fig.~\ref{fig:basic_diamond}(b), exhibits many nearly degenerate states near $E=0$, alongside distinct groups of corner-localized states symmetric about zero energy. The corresponding spin-resolved LDOS in Fig.~\ref{fig:basic_diamond}(c) reveals that the corner spectral weight is predominantly distributed over four sites at each tip. Remarkably, spin-polarized corner states emerge even in the absence of the staggered exchange term $m$. While the conventional square termination exhibits spin-balanced corners at $m=0$, the diamond-shaped termination spatially separates the two spin projections, with opposite corners carrying the same polarization and neighboring corners exhibiting opposite spin projections. This observation demonstrates that the interplay between spin-dependent hopping anisotropy and microscopic boundary termination provides an alternative mechanism for generating spin-polarized corner states.
The edge states also exhibit a distinct spatial organization, with the dominant spin polarization changing along each diagonal edge and approximately balanced spin contributions near its midpoint. These results highlight the sensitivity of both corner and edge spin textures to the microscopic termination, even when the underlying bulk Hamiltonian remains unchanged.

\begin{figure}[h]
    \centering
\includegraphics[width=\linewidth]{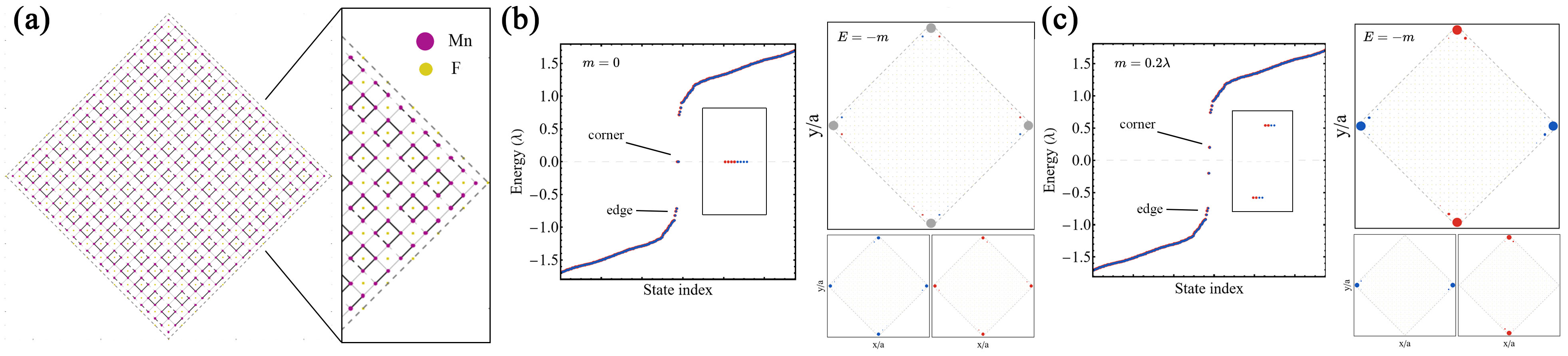}
   \caption{Effective altermagnetic BBH model on the Mn sublattice of Mn$_2$F$_2$. (a) Diamond-shaped flake and enlarged view of the microscopic hopping pattern. Purple and golden disks represent Mn and F atoms, respectively. Only Mn sites participate in the effective Hamiltonian. (b),(c) Energy spectra and spin-resolved corner LDOS at $E\simeq-m$ for $m=0$ and $m=0.2\lambda$, respectively. Insets: corner-states. The upper spatial maps display the combined spin contributions, while the lower maps show the individual spin projections. Blue, red, and gray indicate spin-up, spin-down, and balanced contributions, respectively. Parameters are $\gamma_0=0.2\lambda$ and $\delta\gamma=0.1\lambda$.}
   \label{fig:efetivo_Mn}
\end{figure}

Motivated by the first-principles results presented in the main text, where the spin polarization and corner-state spectral weight are predominantly concentrated on the Mn sites, we construct a simplified effective model by embedding the altermagnetic BBH Hamiltonian into the Mn sublattice of Mn$_2$F$_2$. As illustrated in Fig.~\ref{fig:efetivo_Mn}(a), we keep the physical in-plane coordinates of the Mn atoms (purple disks), assigning a single effective orbital to each magnetic site. The F atoms (golden disks) are displayed solely as a structural reference and are excluded from the effective Hamiltonian. Unlike the direct diamond-shaped cut previously discussed, this construction accommodates the alternating BBH hopping pattern along the diagonal directions of the original crystal lattice, preserving the characteristic boundary termination of the quadrupole model. Consequently, the corner states remain separated in energy from the edge states.
For $m=0$, Fig.~\ref{fig:efetivo_Mn}(b) reveals eight nearly degenerate corner states at $E=0$, with equal contributions from both spin sectors at each corner. Introducing a finite staggered exchange term, $m=0.2\lambda$, splits the corner manifold into two quartets at $E\simeq\pm m$. As shown in Fig.~\ref{fig:efetivo_Mn}(c), the states at $E\simeq-m$ exhibit a pronounced spatial separation of the spin projections, with spin-up contributions concentrated at the horizontal corners and spin-down contributions at the vertical corners. The complementary spin configuration is recovered at $E\simeq+m$. These results demonstrate that the effective model restricted to the magnetic sublattice captures the essential features of the spin-polarized corner states obtained from first-principles calculations, including their localization at Mn sites and the alternating spin polarization between adjacent corners. Furthermore, comparison with the previous termination highlights the importance of the microscopic bond connectivity in determining the boundary spectrum of diamond-shaped flakes.

\section{Alternative altermagnetic BBH model}
\begin{figure}[h]
\centering
\includegraphics[width=0.8\linewidth]{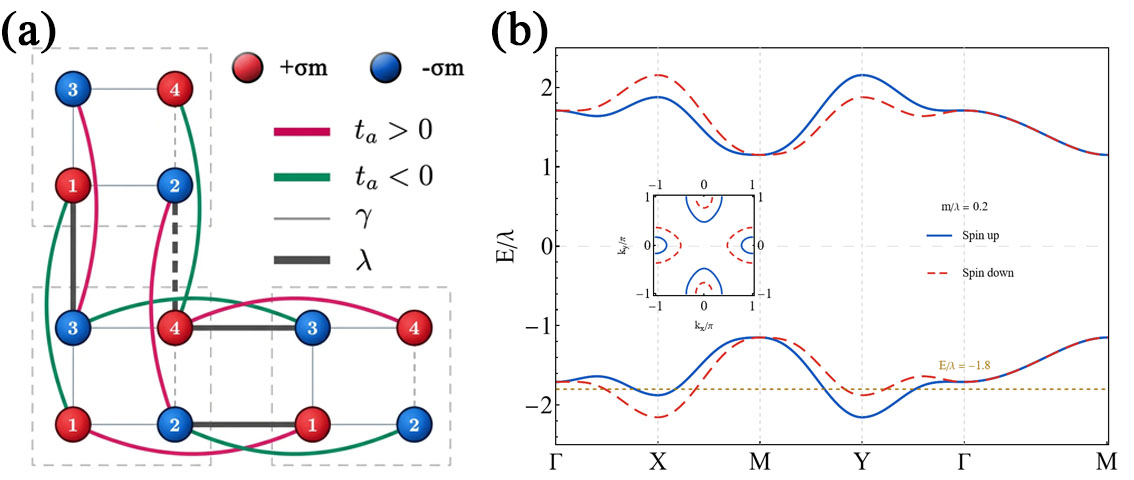}
\caption{Alternative altermagnetic BBH model. (a) Real-space hopping configuration. Purple and green bonds represent positive and negative third-nearest-neighbor hoppings of magnitude $t_a/2$, respectively. Red and blue disks indicate the staggered onsite contributions $\pm\sigma m$, while dashed gray squares delimit the unit cells. (b) Spin-resolved electronic band structure for $\gamma=0.2\lambda$, $m=0.2\lambda$, and $t_a=0.7\lambda$.}
\label{fig_sup_ta}
\end{figure}

In the main text, we introduce a spin-dependent intracell hopping anisotropy to generate a $d_{x^2-y^2}$-wave spin splitting in the BBH model. Here, we investigate an alternative microscopic mechanism for realizing altermagnetic spin splitting while preserving the four-orbital unit cell illustrated in Fig.~\ref{fig1}(a). In this construction, both intracell and intercell BBH hoppings are spin independent, whereas an additional anisotropic hopping connects equivalent orbitals in neighboring unit cells. Following the basis ordering introduced in the main text, the Hamiltonian reads
\begin{equation}
\begin{aligned}
H(\bm{k})={}&\sigma_0\otimes H_{\mathrm{BBH}}(\bm{k})+t_a d(\bm{k})\sigma_0\otimes M+m\sigma_z\otimes M,
\end{aligned}
\label{eq:alternative_alt_bbh}
\end{equation}
where $d(\bm{k})=\cos k_x-\cos k_y$, $M=\mathrm{diag}(1,-1,-1,1)$, and $\sigma_0$ and $\sigma_z$ act on the physical spin degrees of freedom. Hereafter, the lattice constant is set to unity. The microscopic origin of the cosine-difference term can be understood from its real-space representation. Defining $s_\alpha=M_{\alpha\alpha}$, the additional hopping contribution is given by
\begin{equation}
\begin{aligned}
\hat{H}_a=\frac{t_a}{2}\sum_{\bm{R},\alpha,\sigma}s_\alpha\Bigl[&c^\dagger_{\bm{R}+\bm{a}_x,\alpha\sigma}c_{\bm{R},\alpha\sigma}
-c^\dagger_{\bm{R}+\bm{a}_y,\alpha\sigma}c_{\bm{R},\alpha\sigma}+\mathrm{H.c.}\Bigr],
\end{aligned}
\label{eq:alternative_real_space}
\end{equation}
where $\bm{a}_x$ and $\bm{a}_y$ denote the primitive lattice vectors along the $x$ and $y$ directions, respectively. The hopping amplitudes along these directions are therefore $+s_\alpha t_a/2$ and $-s_\alpha t_a/2$. Consequently, orbitals 1 and 4 acquire hopping amplitudes $(+t_a/2,-t_a/2)$, whereas orbitals 2 and 3 exhibit the opposite anisotropy, $(-t_a/2,+t_a/2)$. As illustrated in Fig.~\ref{fig_sup_ta}(a), these additional bonds connect identical orbitals belonging to adjacent unit cells and, therefore, preserve the sublattice index. For the orbital positions adopted in the main text, the conventional BBH bonds, the diagonal intracell bonds, and the additional anisotropic bonds correspond to distances $a/2$, $a/\sqrt{2}$, and $a$, respectively, where $a$ is the lattice constant. Accordingly, the additional contribution corresponds to third-nearest-neighbor hoppings. Fourier transformation of Eq.~\eqref{eq:alternative_real_space} directly yields the momentum-dependent term $t_a(\cos k_x-\cos k_y)M$ within each spin sector.

The coefficient $t_a$ describes an effective orbital-dependent hopping anisotropy along the two crystallographic directions. Although this contribution is spin independent, its interplay with the staggered exchange term generates a momentum-dependent spin splitting through their common orbital matrix $M$. Since the conventional BBH Hamiltonian satisfies $\{H_{\mathrm{BBH}},M\}=0$ and $M^2=I_4$, the spin-resolved energy spectrum is given by
\begin{equation}
E_{\sigma,\pm}(\bm{k})=\pm\sqrt{|q_x|^2+|q_y|^2+\left[t_ad(\bm{k})+\sigma m\right]^2},
\label{eq:alternative_energies}
\end{equation}
where $\sigma=\pm1$ denotes the spin projection and $q_j=\gamma+\lambda e^{-ik_j}$, with $j=x,y$. Each energy branch remains twofold degenerate within its respective spin sector. The difference between the squared energies of opposite spins reads
\begin{equation}
(E_{\uparrow,\pm})^2-(E_{\downarrow,\pm})^2=4mt_a(\cos k_x-\cos k_y).
\label{eq:alternative_splitting}
\end{equation}
Consequently, both $t_a$ and $m$ must be finite to generate altermagnetic spin splitting. The resulting $d_{x^2-y^2}$-wave symmetry enforces spin degeneracy along the diagonal directions $k_x=\pm k_y$ and reverses the predominant spin character between the $X$ and $Y$ high-symmetry points, as illustrated in Fig.~\ref{fig_sup_ta}(b).

Both microscopic mechanisms yield the same momentum dependence of the squared-energy spin splitting. In particular, the two expressions become identical when $\lambda\delta\gamma=mt_a$. However, the spin-independent contributions to their respective energy spectra remain different. The models differ in their chiral symmetry. In the present construction, the complete spin-resolved Hamiltonian satisfies
\begin{equation}
\{H_\sigma(\bm{k}),M\}=2\left[t_ad(\bm{k})+\sigma m\right]I_4.
\label{eq:alternative_chiral}
\end{equation}
Consequently, the additional same-sublattice hopping explicitly breaks the original BBH chiral symmetry even in the absence of staggered exchange ($m=0$). Nevertheless, the energy spectrum remains symmetric around zero energy owing to the mutually anticommuting Dirac matrices entering the Hamiltonian. In contrast, the spin-dependent intracell hopping anisotropy introduced in the main text preserves chiral symmetry at $m=0$, allowing altermagnetic spin splitting to coexist with the chiral-symmetric quadrupolar regime. This distinction motivates the choice of the latter construction to independently investigate the effects of spin-dependent hopping anisotropy and staggered exchange on the boundary states.

\subsection{Symmetries}
The Hamiltonian conserves spin projection along $z$ and decomposes into two independent four-band blocks,
\begin{equation}
H_\sigma(\bm{k})=H_{\mathrm{BBH}}(\bm{k})+\left[t_ad(\bm{k})+\sigma m\right]M.
\end{equation}
For isotropic BBH hoppings, $\gamma_x=\gamma_y=\gamma$ and $\lambda_x=\lambda_y=\lambda$, the relevant crystalline operation is the fourfold spatial rotation $C_{4z}:(k_x,k_y)\mapsto(-k_y,k_x)$. In the orbital basis adopted in the main text, this operation is represented by the unitary matrix
\begin{equation}
U_{C_4}=\begin{pmatrix}
0&0&1&0\\
1&0&0&0\\
0&0&0&1\\
0&-1&0&0
\end{pmatrix},
\label{eq:alternative_rotation}
\end{equation}
where the relative minus sign accounts for the gauge convention associated with the BBH $\pi$ flux \cite{BenalcazarPRB2017}. This representation satisfies
\begin{align}
U_{C_4}H_{\mathrm{BBH}}(\bm{k})U_{C_4}^{\dagger}&=H_{\mathrm{BBH}}(C_{4z}\bm{k}),\\
U_{C_4}MU_{C_4}^{\dagger}&=-M.
\end{align}

Under the same spatial rotation, the $d$-wave form factor changes sign according to $d(C_{4z}\bm{k})=\cos k_y-\cos k_x=-d(\bm{k})$. The simultaneous sign reversal of the momentum-dependent form factor and the orbital matrix $M$ preserves the fourfold symmetry of the anisotropic hopping contribution. Consequently, for $m=0$, each spin block independently preserves the fourfold spatial rotation symmetry, and the two spin sectors remain identical.

A finite staggered exchange term breaks physical time-reversal symmetry and the individual fourfold rotation symmetry of each spin sector, since $\sigma mM\rightarrow-\sigma mM$ under $C_{4z}$. The spatial rotation consequently exchanges the two spin blocks,
\begin{equation}
U_{C_4}H_\sigma(\bm{k})U_{C_4}^{\dagger}=H_{-\sigma}(C_{4z}\bm{k}).
\label{eq:alternative_spin_exchange}
\end{equation}
The spatial rotation combines with a $\pi$ spin rotation about $x$, transforming $s_z\rightarrow-s_z$. The resulting spin-space symmetry $[C_{2x}\Vert C_{4z}]$ is represented, up to an overall phase, by $\widetilde{U}_{C_4}=s_x\otimes U_{C_4}$ and satisfies
\begin{equation}
\widetilde{U}_{C_4}H(\bm{k})\widetilde{U}_{C_4}^{\dagger}=H(C_{4z}\bm{k}).
\label{eq:alternative_combined_symmetry}
\end{equation}

Thus, both constructions share the combined spin-space rotation symmetry underlying their $d$-wave altermagnetic spin splitting. Their microscopic origins, however, are distinct. In the alternative model, the staggered exchange term breaks time-reversal symmetry and cooperates with the orbital-dependent hopping anisotropy to generate spin splitting. In the model introduced in the main text, the spin-dependent intracell hopping anisotropy already breaks time-reversal symmetry for $\delta\gamma\neq0$, even at $m=0$. This allows the emergence of spin-selective boundary states while preserving the original BBH chiral symmetry and separates the effects of altermagnetic spin splitting from those of staggered exchange.

\end{document}